\documentclass[%
 reprint,
 superscriptaddress,
 amsmath,amssymb,
 aps,
 prb,
 longbibliography
]{revtex4-2}

\usepackage{graphicx}
\usepackage{physics}
\usepackage[utf8]{inputenc}
\usepackage[T1]{fontenc}
\usepackage{amsmath}
\allowdisplaybreaks
\usepackage{amssymb}
\usepackage{bm}
\usepackage[normalem]{ulem}
\usepackage[dvipsnames]{xcolor}
\usepackage{hyperref}
\hypersetup{
	colorlinks=true,
	linkcolor=blue,
	filecolor=magenta,      
	urlcolor=red,
	citecolor=red,
	anchorcolor=blue,
}
\usepackage{comment}
\usepackage{soul}

\usepackage{pifont}
\newcommand{\cmark}{\ding{51}} 
\newcommand{\xmark}{\ding{55}} 

\DeclareUnicodeCharacter{2009}{\,}
\DeclareUnicodeCharacter{2013}{--}
\DeclareUnicodeCharacter{2014}{---}

\newcommand{\obr}[1]{\left(#1\right)}   
\newcommand{\sbr}[1]{\left[#1\right]}   
\newcommand{\muB}{\mu_\mathrm{B}}

\newcommand{\ddt}{\widetilde{\downarrow \downarrow}}
\newcommand{\udt}{\widetilde{\uparrow \downarrow}}
\newcommand{\dut}{\widetilde{\downarrow \uparrow}}
\newcommand{\uut}{\widetilde{\uparrow \uparrow}}

\renewcommand{\dd}{\downarrow \downarrow}
\newcommand{\ud}{\uparrow \downarrow}
\newcommand{\du}{\downarrow \uparrow}
\newcommand{\uu}{\uparrow \uparrow}

\newcommand{\strike}[1]{%
  \ifmmode
    \text{\sout{\ensuremath{#1}}}%
  \else
    \sout{#1}%
  \fi
}

\begin{document}


\title{Readout error and readout-induced leakage \\ for semiconductor spin qubits with a micromagnet}

\author{Sudipto Das}
\affiliation{%
 Department of Theoretical Physics, Institute of Physics, Budapest University of Technology and Economics, M\H{u}egyetem rkp. 3., H-1111 Budapest, Hungary
}%

\author{Domonkos Svastits}
\affiliation{%
 Department of Theoretical Physics, Institute of Physics, Budapest University of Technology and Economics, M\H{u}egyetem rkp. 3., H-1111 Budapest, Hungary
}%
\affiliation{Qutility $@$ Faulhorn Labs, Budapest, Hungary}

\author{Aritra Sen}
\affiliation{%
 Department of Theoretical Physics, Institute of Physics, Budapest University of Technology and Economics, M\H{u}egyetem rkp. 3., H-1111 Budapest, Hungary
}%

\author{Andr\'as P\'alyi}
\affiliation{%
 Department of Theoretical Physics, Institute of Physics, Budapest University of Technology and Economics, M\H{u}egyetem rkp. 3., H-1111 Budapest, Hungary
}%
\affiliation{HUN-REN-BME-BCE Quantum Technology Research Group, Budapest University of Technology and Economics, M\H{u}egyetem rkp. 3., H-1111 Budapest, Hungary}

\date{\today}

\begin{abstract}
Electron spin states confined in semiconductor quantum dots constitute a promising physical platform for the realization of a scalable, universal quantum computing architecture. 
In such devices, readout is typically achieved by Pauli-blockade spin-to-charge conversion in a double quantum dot (DQD) and subsequent charge sensing using a nearby quantum point contact (QPC) or single-electron transistor. 
Often, micromagnets are used to provide a magnetic-field gradient enabling single-qubit gates with electric drive. 
In this work, we investigate two different mechanisms during charge sensing with a QPC that can cause unwanted back-action. 
Firstly, a finite residual tunneling amplitude inside the DQD can lead to leakage and reduced readout fidelity. 
Secondly, due to the magnetic field gradient and the fluctuating electric field caused by the QPC electrons, the spins feel a fluctuating magnetic field. 
This can lead to leakage from the computational subspace even when tunneling between the dots of the DQD is completely switched off.
The latter mechanism is `hidden', i.e., leakage has no effect on the charge sensor's signal.
We further quantify how instrumental noise and QPC charge noise influences the quality of the readout and alter the optimal integration time. 
Our results show that leakage due to measurement back-action can be a dominant error source in the presence of a micromagnet, and we suggest possible practical strategies for its mitigation.

\end{abstract}

\maketitle


\section{Introduction}
\label{sec:introduction}

Semiconductor spin qubits \cite{Loss1998} are a promising platform for quantum information processing because of their small device footprint, electrical tunability, long coherence times, and compatibility with established semiconductor-fabrication technologies~\cite{Zwanenburg2013SiQuantElec,Burkard2023review,Chatterjee2021SemiconductorPractice}. 
In particular, silicon quantum dots have the potential to combine existing semiconductor manufacturing capability with advanced cryo-electronics towards the prospect of dense qubit integration for scalable device architectures~\cite{Gonzalez-Zalba2021ScalingTechnology,Zwerver2022,Steinacker2025,Xue2021cmos}. 
Achieving this potential, however, requires not only high-fidelity qubit manipulation~\cite{Yoneda2018,Philips2022,Wu2026simultaneous} but also fast and reliable measurement~\cite{Connors2020GateRfRapid,Blumoff2022} {with the goal to preserve the state for quantum error correction}~\cite{Nakajima2019QNDSi,Xue2022,Takeda2022QuantumQubits,Undseth2026weight}.

In silicon electron-spin qubits, electrons are confined in gate-defined quantum dots, with electrostatic gates controlling the orbital energies and interdot tunneling amplitudes. 
Single-qubit rotations are commonly implemented through electrically driven spin resonance~\cite{Golovach2006edsr,Nowack2007CoherentFields,Yoneda2014FastSpins}.
A micromagnet~\cite{PioroLadriereNatPhys2008,Unseld2025} integrated with the quantum-dot array generates spatially varying local magnetic fields, enabling electric-dipole spin resonance (EDSR) and frequency-selective qubit addressability~\cite{Tokura2006CoherentField,PioroLadriereNatPhys2008,Watson2018}. 
Readout is typically performed by first converting the spin state into a distinguishable charge configuration~\cite{HansonReview}, for example through Pauli spin blockade (PSB)~\cite{OnoScience2002} or spin-selective tunneling~\cite{Elzerman2004Single-shotDot}, and subsequently detecting this charge configuration using a nearby quantum point contact (QPC)~\cite{Petta2005,Elzerman2004Single-shotDot,Gustavsson2006countingstat,Field1993ChargeSensing,Prance2012qpcPRL,Thalakulam2011qpcPRB}, single-electron transistor \cite{BuehlerAPL2005,Huang2024Nature1KSiMOS}, or sensor quantum dot \cite{Barthel2010}. 
Readout is a critical component of quantum computers, hence substantial efforts are devoted to understand its fundamental and technological limitations, and to optimize its performance \cite{Kelly2026identification,vonHorstig2025,Sen2023,svastits_2026_ReadoutSweetSpots}.

Measurement backaction is the change in a system's quantum state caused by its interaction with the detector.
The standard example is the collapse of a qubit superposition onto the eigenstate corresponding to the measurement outcome, in the case of an ideal projective measurement~\cite{NielsenChuang2010,WisemanMilburn2009,Clerk2010}.
However, during charge sensing, the effect of the QPC can go beyond wave-function collapse of the qubit: it can also drive transitions between states of the double quantum dot (DQD)~\cite{Taubert2008QPCBackaction,YoungClerk2010Backaction}.
A transition out of the computational subspace constitutes leakage~\cite{Hazra2025,Andrews2019leakageHRL} and can go undetected if it preserves the dot occupations.
Backaction can also change the charge configuration while the sensor is still acquiring the signal used to identify it.
If the sensor induces a charge transition early in the measurement, the time-averaged current may primarily reflect the new charge configuration.
Even a faithfully recorded current can then lead to an incorrect assignment of the \emph{initial} charge configuration and hence of the spin state mapped onto it~\cite{svastits_2026_ReadoutSweetSpots}.

In this work, we investigate readout infidelity and leakage for semiconductor charge and spin qubits, using the qubit-measures-qubit (QMQ) model, in which successive QPC electrons probe the DQD charge~\cite{svastits_2026_ReadoutSweetSpots}.
We first determine how instrumental noise in the readout circuit~\cite{Vigneau2023,Curry2019CryogenicAmplifiers} and low-frequency charge noise~\cite{Paladino_1ovfnoiseRevModP,Connors2022}, modeled as a quasistatic fluctuation of the QPC tunneling amplitude, affect charge discrimination and the optimal integration time.
For PSB readout of a silicon DQD in the presence of a micromagnet, we identify two mechanisms of sensor-induced leakage and derive rate equations for the associated transitions.
One mechanism is induced by residual interdot tunneling and can lead to both leakage and errors in the inferred initial charge state.
The other arises from the combined effect of the sensor’s electric field and the micromagnet field gradient and can produce leakage even when interdot tunneling is switched off.

The remainder of this paper is organized as follows. Section~\ref{sec:charge-qubit} introduces the QMQ model for charge-qubit readout, defines the relevant figures of merit, the measurement rate, and incorporates instrumental and QPC low-frequency charge noise. 
Section~\ref{sec:spin-qubit} extends the model to spin-qubit readout in the presence of a micromagnet, defines the relevant figures of merit, identifies the transitions,  and analyzes their influence on readout metrics in addition to the instrumental and QPC charge noise.
Section \ref{sec:discussion} provides a discussion and outlook, while 
Sec.~\ref{sec:conclusions} summarizes the main results and their implications for device design. 
Appendix~\ref{app:micromagnet-rates} specifies the local magnetic fields induced by a micromagnet and tunneling-assisted transition-rate hierarchy, while Appendix~\ref{app:esd-electrostatics} presents the electrostatic model used to estimate QPC-induced orbital displacements and their conversion into local magnetic-field fluctuations.

\section{Charge-qubit readout}
\label{sec:charge-qubit}

\begin{figure}[t]
    \centering
    \includegraphics[width=\linewidth]{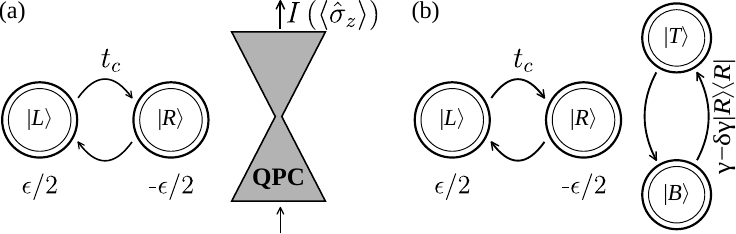}
    \caption{Qubit-measures-qubit (QMQ) model for charge-qubit readout.
    (a) A single electron in a double quantum dot forms the charge qubit, with localized states $\ket{L}$ and $\ket{R}$, on-site energies $\pm\epsilon/2$, and interdot tunnel coupling $t_c$. 
    A nearby quantum point contact (QPC) senses the charge state through its state-dependent current.
    (b) In the QMQ model, the QPC is represented by a meter qubit with states $\ket{B}$ and $\ket{T}$. 
    Its tunneling amplitude is $\gamma$ when the charge qubit occupies $\ket{L}$ and $\gamma-\delta\gamma$ when it occupies $\ket{R}$, reflecting the electrostatic repulsion between the QPC electron and the electron on the right dot. 
    }
    \label{fig:qmq_chargequbit}
\end{figure}

The conductance of a charge sensor \cite{Field1993ChargeSensing} is sensitive to the electrostatic potential of its environment, such that the displacement of a single electron in a DQD adjacent to the sensor produces a measurable change in the current flowing through the sensor. 
For a single electron confined in a DQD, the aim is to determine whether the electron occupies the left or right dot. 
A QPC provides such a detector: it is a narrow conducting constriction whose transmission depends sensitively on the surrounding charge configuration. 
The electron’s position in the DQD modifies this transmission, 
implying that the current flowing through the QPC is different for the two charge states of the DQD
(Fig.~\ref{fig:qmq_chargequbit}(a)) \cite{Elzerman2003ChargeReadout}. 
Because individual QPC electrons are transmitted or reflected probabilistically, the measured time-dependent current signal is inherently random. 
The charge state is inferred from such a random signal, often after time-averaging the signal over a time window called the integration time.

To describe both the information acquired through this current signal and the accompanying measurement back-action, we use the QMQ model of Ref.~\onlinecite{svastits_2026_ReadoutSweetSpots}.
In this description, the QPC is represented by an auxiliary DQD, the meter qubit, whose two basis states encode the incident and transmitted carrier states (Fig.~\ref{fig:qmq_chargequbit}(b)).
Repeated interactions between the charge qubit and 
the successive electrons arriving to the QPC 
generate the time-dependent current signal on which the binary inference of the qubit state is based.
Below, we summarize the QMQ model, as well as related mechanism of readout error, based on Ref.~\cite{svastits_2026_ReadoutSweetSpots}, in Sec.~\ref{sec:qmq_recap}, \ref{subsec:charge-metrics}, and \ref{subsec:noiseless_measurement_rate}.
In Sec.~\ref{sec:chargequbitextranoise}, we go beyond Ref.~\cite{svastits_2026_ReadoutSweetSpots} to quantify how two additional noise sources, instrumental noise of the readout circuit, and charge noise acting on the QPC, influences readout error.

\subsection{QMQ model}
\label{sec:qmq_recap}

The charge qubit is formed \cite{svastits_2026_ReadoutSweetSpots} by a single electron in a DQD, with charge basis states $\ket{L}$ and $\ket{R}$ and Hamiltonian
\begin{equation}
    \hat H_{\mathrm{charge}}=\frac{\epsilon}{2}\,\hat\sigma_z+t_c\,\hat\sigma_x,
    \label{eq:H_charge}
\end{equation}
where $\epsilon$ is the on-site energy detuning and $t_c$ is the interdot tunnel coupling. 
The Pauli operators $\hat\sigma_{x,z}$ act in the charge basis, with $\hat\sigma_z=\dyad{L}-\dyad{R}$. 
We denote the excited and ground eigenstates of $\hat H_{\mathrm{charge}}$ at the readout point by $\ket{e}$ and $\ket{g}$, respectively. 
We use $\epsilon > 0$, so that $\ket{e}=\ket{L}$ and $\ket{g}=\ket{R}$ when interdot tunneling vanishes, i.e., $t_c=0$.

The QPC sensor is represented \cite{svastits_2026_ReadoutSweetSpots} by another single-electron DQD, the \emph{meter}. 
Its basis states $\ket{B}$ and $\ket{T}$ represent the bottom and top leads, respectively, and its Hamiltonian is
\begin{equation}
    \hat H_{\mathrm m}=\gamma\,\hat\tau_x.
    \label{eq:H_meter_c}
\end{equation}
Here, $\gamma$ is the tunneling amplitude of the meter and $\hat\tau_x=\ketbra{B}{T}+\ketbra{T}{B}$ is the Pauli operator for the meter. 
The Coulomb repulsion between the DQD electron and the QPC electron is described \cite{svastits_2026_ReadoutSweetSpots} by the qubit-meter interaction Hamiltonian,
\begin{equation}
    \hat H_{\mathrm{int}}^c
    =-\delta\gamma\,\dyad{R}\otimes\hat\tau_x,
    \label{eq:H_int_c}
\end{equation}
describing the effect that the occupation of the right dot reduces the meter's tunneling amplitude from $\gamma$ to $\gamma-\delta\gamma$. 
We assume $\delta\gamma\ll\gamma$ throughout. 
The total Hamiltonian of the qubit-meter system \cite{svastits_2026_ReadoutSweetSpots} is,
\begin{equation}
    \hat H_{\mathrm{tot}}
    =\hat H_{\mathrm{charge}}+\hat H_{\mathrm m}
     +\hat H_{\mathrm{int}}^c,
    \label{eq:H_tot_c}
\end{equation}
with identity operators on the complementary subsystem understood.

Readout consists of $N\gg1$ successive \emph{indirect measurements}, each comprising three steps~\cite{svastits_2026_ReadoutSweetSpots}:
(i) the meter is initialized in $\ket{B}$;
(ii) the qubit--meter system evolves under $\hat H_{\mathrm{tot}}$ for a
time $\Delta\tau$, with $\hat U_{\mathrm{tot}}=\exp(-i\hat H_{\mathrm{tot}}\Delta\tau/\hbar)$; and
(iii) the meter is projectively measured in the $\{\ket{B},\ket{T}\}$ basis.
A single indirect measurement outcome is $0$ for a reflected electron, found in $\ket{B}$, and $1$ for a transmitted electron, found in $\ket{T}$. 
We choose \cite{svastits_2026_ReadoutSweetSpots}
\begin{equation}
    \Delta\tau=\frac{\pi\hbar}{4(\gamma-\delta\gamma/2)},
    \label{eq:measurement_time_step}
\end{equation}
which places the state-averaged QPC transmission probability at $1/2$ for $t_c=0$.
This corresponds to the QPC being tuned to half the conductance quantum and provides a sensitive operating point for charge detection. 
The total \emph{integration time} is $\tau_{\mathrm{int}}=N\Delta\tau$.
For the charge-qubit QMQ simulation, we used \cite{svastits_2026_ReadoutSweetSpots} the following parameters throughout,
\begin{subequations}
    \begin{align}
        \epsilon = &20 \, \mu\rm{eV}\\ 
        \gamma = &5\,  \mu\rm{eV}, \\
        \delta\gamma = & 0.5\, \mu\rm{eV},\\
        \Delta\tau = & 0.11\, \rm{ns},
    \end{align}
    \label{eq:chargequbit-parameters}
\end{subequations}
which in accordance with the typical experimental set-up \cite{Elzerman2004Single-shotDot,svastits_2026_ReadoutSweetSpots}.

For a premeasurement qubit state $\hat\rho^{\mathrm{pre}}$, the
unnormalized states after a single indirect measurement conditioned on the two outcomes \cite{svastits_2026_ReadoutSweetSpots} are,
\begin{subequations}
\label{eq:rho_post_U}
\begin{align}
    \hat\rho_0^{\mathrm{post}}
    &=\mathrm{Tr}_{\mathrm m}\!\left[
      \dyad{B}\,\hat U_{\mathrm{tot}}
      \bigl(\hat\rho^{\mathrm{pre}}\otimes\dyad{B}\bigr)
      \hat U_{\mathrm{tot}}^\dagger\dyad{B}\right],
    \\
    \hat\rho_1^{\mathrm{post}}
    &=\mathrm{Tr}_{\mathrm m}\!\left[
      \dyad{T}\,\hat U_{\mathrm{tot}}
      \bigl(\hat\rho^{\mathrm{pre}}\otimes\dyad{B}\bigr)
      \hat U_{\mathrm{tot}}^\dagger\dyad{T}\right],
\end{align}
\end{subequations}
where $\mathrm{Tr}_{\mathrm m}$ traces out the meter and identity operators on the qubit in the meter projectors are implicit. 
Equivalently, the two \emph{single indirect measurement operators} \cite{svastits_2026_ReadoutSweetSpots} acting on the qubit are 
\begin{equation}
    \hat M_0={}_{\mathrm m}\!\bra{B}\hat U_{\mathrm{tot}}\ket{B}_{\mathrm m},
    \qquad
    \hat M_1={}_{\mathrm m}\!\bra{T}\hat U_{\mathrm{tot}}\ket{B}_{\mathrm m}.
    \label{eq:single_step_M}
\end{equation}
The subscript $\mathrm m$ indicates that these matrix elements are taken only over the meter degrees of freedom. 
The corresponding \emph{measurement operations} are superoperators,
\begin{equation}
    \hat\rho_b^{\mathrm{post}}
    \equiv \mathcal M_b[\hat\rho^{\mathrm{pre}}]
    =\hat M_b\hat\rho^{\mathrm{pre}}\hat M_b^\dagger,
    \qquad b\in\{0,1\}.
    \label{eq:single_step_state}
\end{equation}
The trace of $\hat\rho_b^{\mathrm{post}}$ gives the probability of outcome $b$; division by this trace gives the normalized conditional state.

For successive indirect measurements \cite{Goan2001ContinuousMeasurement}, it is useful to represent $\mathcal M_b$ by the \emph{transfer matrix} \cite{svastits_2026_ReadoutSweetSpots},
\begin{equation}
    \Upsilon_b=M_b^*\otimes M_b,\qquad b\in\{0,1\},
    \label{eq:transfer_matrix}
\end{equation}
where $M_b$ is the matrix representation of the operator, $\hat M_b$. We use column-wise vectorization,
$\operatorname{vec}(\rho)=(\rho_{ee},\rho_{ge},\rho_{eg},\rho_{gg})^T$,
so that $\operatorname{vec}(\mathcal M_b[\rho])=\Upsilon_b\operatorname{vec}(\rho)$.

Let $\hat\rho_j^{(n)}$ denote the unnormalized qubit state after $n$ indirect measurements conditioned on $j$ transmitted electrons, irrespective of their order.
These states obey
\begin{equation}
    \hat\rho_j^{(n+1)}
    =\mathcal M_0[\hat\rho_j^{(n)}]
     +\mathcal M_1[\hat\rho_{j-1}^{(n)}],
    \label{eq:count_recursion}
\end{equation}
with $\hat\rho_0^{(0)}=\hat\rho^{\mathrm{pre}}$ and states outside the
allowed range set to zero. 
This recursion can equivalently be implemented using Eq.~\eqref{eq:transfer_matrix}. 
The QPC measurement record is a bitstring of length $N$, with each bit indicating whether an electron was transmitted or reflected.
We denote the total number of transmitted electrons by $N_t$ and define the transmission ratio as $k=N_t/N$.
The transfer matrix representing the count-conditioned map $\hat\rho_{\rm pre}\mapsto\hat\rho_{N_t}^{(N)}$ is denoted by $\Upsilon_{N_t}^{(N)}$.

A binary readout outcome is obtained by applying an inference rule to $k$.
For equally likely initial states, the maximum-likelihood rule \cite{DAnjouCoish2014OptimalReadout, svastits_2026_ReadoutSweetSpots} assigns outcome $e$ if $P_e(k)>P_g(k)$ and outcome $g$ otherwise, where $P_r(k)$ is the probability of obtaining $k$ transmitted electrons for initial state $\ket{r} \in \{\ket{e}, \ket{g}\}$. 
We use a threshold implementation that assigns $e$ when $k>k_c$ and $g$ otherwise.
At the chosen operating point and for vanishing residual tunneling, $t_c=0$, the symmetry and single crossing of the two count distributions make $k_c=1/2$ the maximum-likelihood decision threshold~\cite{svastits_2026_ReadoutSweetSpots}.
The \emph{full-readout measurement operations} \cite{svastits_2026_ReadoutSweetSpots}, including this inference rule, are
\begin{align}
    \mathcal M_e[\hat\rho^{\mathrm{pre}}]
    &=\sum_{N_t>N/2}\hat\rho_{N_t}^{(N)},\nonumber\\
    \mathcal M_g[\hat\rho^{\mathrm{pre}}]
    &=\sum_{N_t\leq N/2}\hat\rho_{N_t}^{(N)}.
    \label{eq:M_from_transfer}
\end{align}
They give the unnormalized states conditioned on the inferred outcome,
\begin{equation}
    \hat\rho_{e/g}^{\mathrm{post}}
    =\mathcal M_{e/g}[\hat\rho^{\mathrm{pre}}],
    \label{eq:rho_post_noiseless}
\end{equation}
whose traces are the corresponding outcome probabilities. 
Unlike $\mathcal M_{0/1}$, which describe one QPC electron, $\mathcal M_{g/e}$ describe the entire sequence of $N$ indirect measurements followed by the maximum likelihood inference based on the transmission ratio $k$.
Summing over the inferred outcomes gives the unconditional postmeasurement state,
\begin{equation}
    \hat\rho^{\mathrm{post}}
    =\mathcal M[\hat\rho^{\mathrm{pre}}]
    =\mathcal M_e[\hat\rho^{\mathrm{pre}}]
     +\mathcal M_g[\hat\rho^{\mathrm{pre}}].
    \label{eq:M_rhopost_connection}
\end{equation}

\subsection{Figure of merit for charge-qubit readout}
\label{subsec:charge-metrics}
Having introduced the QMQ measurement protocol, we now discuss how to quantify the accuracy of charge-qubit readout.
We use the readout infidelity as a figure of merit, defined as the average probability of assigning the wrong classical outcome for equally likely initial states $|e\rangle$ and $|g\rangle$~\cite{svastits_2026_ReadoutSweetSpots,Pereira2022}:
\begin{equation}
    1-\mathcal F
    \equiv1-\frac12\Bigl(
      \mathrm{Tr}\{\mathcal M_e[\dyad{e}]\}
     +\mathrm{Tr}\{\mathcal M_g[\dyad{g}]\}\Bigr).
    \label{eq:infidelity}
\end{equation}
The two traces are the probabilities of correctly identifying the initial excited and ground states, respectively.

For a QMQ simulation initialized in $\ket{r}$, let $\hat\rho_{N_t}^{(N,r)}$ denote the unnormalized qubit state  obtained from Eq.~\eqref{eq:count_recursion}. 
Then, the count probability distribution for $N_t$ transmitted electrons is,
\begin{equation}
    P_r(N_t,N)=\mathrm{Tr}\,\hat\rho_{N_t}^{(N,r)},
    \qquad r\in\{e,g\}.
    \label{eq:charge_count_probability}
\end{equation}
For any given $N$, with proper rescaling of the probability distribution above, we consider the following equivalence,
\begin{equation}
    P_r(k) \equiv P_r(N_t/N) = P_r(N_t, N).
    \label{eq:pdf}
\end{equation}
In the case considered here, the two count distributions $P_{e/g}(N_t,N)$ corresponding  to $\ket{e}$ and $\ket{g}$ initial states are related by reflection about $N/2$ and have a single crossing at the normalized count $k_c=1/2$.
The inference rule therefore reduces to a single threshold: counts $N_t>N/2$ are assigned to the initial state $|e\rangle$, while counts $N_t\leq N/2$ are assigned to $|g\rangle$.
For this symmetric case with a single decision threshold, Eq.~\eqref{eq:infidelity} becomes
\begin{equation}
    1-\mathcal F
    =\frac12\left[
      \sum_{N_t\leq N/2}P_e(N_t,N)
     +\sum_{N_t>N/2}P_g(N_t,N)\right].
    \label{eq:infidelity_count_statistics}
\end{equation}
For $N \gg 1$, the observed count, $N_t$ can be considered as a continuous quantity $x$ with probability distribution $Q_r(x,N)$; then the same assignment rule gives
\begin{equation}
    1-\mathcal F
    =\frac12\left[
      \int_{-\infty}^{N/2}\!Q_e(x,N)\,dx
     +\int_{N/2}^{\infty}\!Q_g(x,N)\,dx\right].
    \label{eq:infidelity_continuous_statistics}
\end{equation}
The continuous formulation will be used later to obtain analytical approximations for the readout infidelity.

\subsection{Measurement rate}
\label{subsec:noiseless_measurement_rate}
We now connect the readout infidelity to the duration of the indirect measurement by introducing the measurement rate, which characterizes how rapidly information about the initial charge state is acquired from the QPC current.

The information available for state assignment is carried by the QPC current. Experimentally, the current is integrated over the integration time \(\tau_{\mathrm{int}}=N\Delta\tau\), yielding the time-averaged output current
\begin{equation}
    I^{\mathrm{out}}(\tau_{\mathrm{int}})
    =\frac{1}{\tau_{\mathrm{int}}}
    \int_0^{\tau_{\mathrm{int}}} I(\tau)\,d\tau
    =\frac{eN_t}{\tau_{\mathrm{int}}}
    ,
    \label{eq:current_noiseless}
\end{equation}
where \(I(\tau)\) denotes the instantaneous QPC current, \(e>0\) is the elementary charge, and \(N_t\) is the number of transmitted electrons during the integration time interval. The statistics of \(I^{\mathrm{out}}(\tau_{\mathrm{int}})\) follow directly from the electron-count probabilities \(P_r(N_t,N)\) in Eq.~\eqref{eq:charge_count_probability} obtained within the QMQ model.
In the absence of measurement-induced transitions between the qubit states (case of vanishing residual tunneling, $t_c = 0$), the electron-count probabilities, \(P_r(N_t,N)\) reduce to a binomial distribution.
At nonzero residual tunneling $t_c > 0$, measurement-induced transitions can change the
qubit state during readout and correlate successive transmission outcomes.
Thus the count probabilities are therefore not generally binomial; the infidelity is nevertheless obtained from Eq.~\eqref{eq:infidelity_count_statistics}. 

Now, we recapitulate the fact \cite{svastits_2026_ReadoutSweetSpots} that the dynamics of information acquisition at vanishing residual tunneling $t_c = 0$ can be characterized by a measurement rate.
In this case $t_c = 0$, the charge-qubit Hamiltonian $\hat H_{\mathrm{charge}}$ commutes with $\hat H_{\mathrm{int}}^c$, the energy eigenstates coincide with the charge states, and readout induces no transitions between them. 
The operators $\hat M_0$ and $\hat M_1$, and hence $\Upsilon_0$ and $\Upsilon_1$, commute.
For the time step in Eq.~\eqref{eq:measurement_time_step}, the
single-electron transmission probabilities from bottom to top dot of the meter are
\cite{svastits_2026_ReadoutSweetSpots}
\begin{subequations}
\label{eq:pe_pg_noiseless}
\begin{align}
    p_e&=\sin^2\!\left(\frac{\gamma\Delta\tau}{\hbar}\right),\\
    p_g&=\sin^2\!\left[\frac{(\gamma-\delta\gamma)\Delta\tau}{\hbar}\right].
\end{align}
\end{subequations}
The transmission probability $p_g$ $(p_e)$ is set to be less (greater) than 1/2, given that the DQD electron is on the right (left) dot.
In the limit $\delta \gamma \ll \gamma$, they lie symmetrically above and below $1/2$:
\begin{equation}
    p_{e/g}=\frac12(1\pm\Delta p),\qquad
    \Delta p=\sin\!\left(\frac{\delta\gamma\Delta\tau}{\hbar}\right).
    \label{eq:delta_p_noiseless}
\end{equation}
The transfer matrix after $N$ indirect measurements reduces to
\begin{equation}
    \Upsilon_{N_t}^{(N)}
    =\binom{N}{N_t}\Upsilon_1^{N_t}\Upsilon_0^{N-N_t}, 
    \label{eq:binomial_noiseless}
\end{equation}
and the count probability distributions in Eq.~\eqref{eq:charge_count_probability} are binomial distributions:
\begin{equation}
    P_r(N_t,N)=\binom{N}{N_t}p_r^{N_t}(1-p_r)^{N-N_t}.
\end{equation}
For $N\gg1$, these binomial distributions can be approximated by Gaussian
distributions. Writing $x$ for the continuous approximation to the transmitted
count $N_t$, we obtain
\begin{equation}
    \mathcal{G}(x; \mu_r, \sigma_s^2)=\frac{1}{\sqrt{2\pi\sigma_s^2}}
      \exp\!\left[-\frac{(x-\mu_r)^2}{2\sigma_s^2}\right],
    \label{eq:pdf_noiless}
\end{equation}
with mean and variance
\begin{equation}
    \mu_r=Np_r,\qquad \sigma_s^2=Np_r(1-p_r).
    \label{eq:sigma_noiseless}
\end{equation}
The variance $\sigma_s^2$ arises from the probabilistic transmission and reflection of individual QPC electrons and therefore represents the shot-noise contribution \cite{Reznikov1995ShotNoise, BlanterButtiker2000ShotNoise, svastits_2026_ReadoutSweetSpots}.
Thus, the QPC shot noise is inherently incorporated into the QMQ framework through the statistics of electron-transmission outcomes, without introducing any additional stochastic noise term.

The two Gaussian distributions corresponding to the initial states $|e\rangle$ and $|g\rangle$ have equal variances and are mirror images of each other about $ N/2$.
Thus, from Eq.~\eqref{eq:infidelity_continuous_statistics} infidelity is,
\begin{equation}
    1-\mathcal F
    \approx
    1-\Phi\!\left(\frac{\mu_e-N/2}{\sigma_s}\right)
    \equiv
    1-\Phi\!\left(\frac{\mu_e-\mu_g}{2 \sigma_s}\right),
    \label{eq:cdf_noiseless}
\end{equation}
where $\Phi(z)$ is the standard normal cumulative distribution function. 
Equation~\eqref{eq:cdf_noiseless} is a Gaussian approximation to the exact binomial assignment error.

As $N$ increases, the separation between the mean counts $\mu_e$ and $\mu_g$ grows proportionally to $N$, whereas the standard deviation, $\sigma_s$ grows proportionally to $\sqrt N$, as shown in Eq.~\eqref{eq:sigma_noiseless}.
The two count distributions therefore become more distinguishable, reducing the readout infidelity.
We characterize the rate of this information acquisition by the \emph{measurement rate} $\Gamma_{\rm{m}}$, defined through
\begin{subequations}
\begin{align}
    \label{eq:measurement_rate_definition}
    1-\mathcal F
    & \approx 1-\Phi\!\left(\sqrt{2\Gamma_{\rm m}\tau_{\mathrm{int}}}\right) \\
    & \approx \frac{\exp(-\Gamma_{\rm m}\tau_{\mathrm{int}})}{\sqrt{4\pi\Gamma_{\rm m}\tau_{\mathrm{int}}}}, \quad \Gamma_{\rm m}\tau_{\mathrm{int}}\gg1.
\end{align}
\end{subequations}
Thus, within the Gaussian approximation, $\Gamma_{\rm m}$ determines the leading exponential decay of the readout infidelity. 
Comparing Eqs.~\eqref{eq:cdf_noiseless} and \eqref{eq:measurement_rate_definition} gives
\begin{align}
    \Gamma_{\rm m}
    &=\frac{1}{2N\Delta\tau}
      \left(\frac{\mu_e-N/2}{\sigma_s}\right)^2\nonumber\\
    &=\frac{1}{2\Delta\tau}\frac{\Delta p^2}{1-\Delta p^2}.
    \label{eq:Gamma_m_exact}
\end{align}
This expression retains the full $\Delta p$ dependence within the Gaussian approximation. 
In the weak-measurement regime $\delta\gamma\Delta\tau/\hbar\ll1$, it reduces to
\begin{equation}
    \Gamma_{\rm m}\approx
    \frac12\left(\frac{\delta\gamma}{\hbar}\right)^2\Delta\tau,
    \label{eq:meas_rate}
\end{equation}
which is the \emph{shot-noise-limited measurement rate} 
\cite{svastits_2026_ReadoutSweetSpots}.

In the weak residual tunneling regime (\(t_c\ll|\epsilon|\)), the measurement rate remains approximately equal to its zero-tunneling value, with corrections of order \(t_c^2/\epsilon^2\). 
Nevertheless, measurement-induced relaxation between the qubit states modifies the electron-count statistics over longer integration times, so the readout infidelity is no longer governed solely by \(\Gamma_{\rm m}\).
To second order in both $t_c$ and $\delta\gamma$, the  relaxation rate is
\cite{svastits_2026_ReadoutSweetSpots}
\begin{equation}
    \Gamma_{\mathrm{rel}}
    =8\frac{t_c^2\delta\gamma^2}{\epsilon^4\Delta\tau}
       \sin^2\!\left(\frac{\epsilon\Delta\tau}{2 \hbar}\right).
    \label{eq:rel_rate}
\end{equation}
In this weak residual tunneling regime, the infidelity is estimated by
\cite{svastits_2026_ReadoutSweetSpots}
\begin{align}
    1-\mathcal F\approx{}&
    1-\Phi\!\left(\sqrt{2\Gamma_{\rm m}\tau_{\mathrm{int}}}\right)
    \nonumber\\
    &+\frac12\left[1-
      e^{-\Gamma_{\mathrm{rel}}\tau_{\mathrm{int}}/2}
      I_0\!\left(\frac{\Gamma_{\mathrm{rel}}\tau_{\mathrm{int}}}{2}\right)
      \right],
    \label{eq:infidelity_tdep_gen}
\end{align}
where $I_0$ is the modified Bessel function of the first kind of order zero. 
The first term describes information gained in the short-time limit; the second describes errors accumulated because of relaxation. 
Their competition can produce a finite optimal integration time and minimum infidelity,
\begin{align}
    \tau_{\mathrm{int}}^{\mathrm{opt}}
    &=\underset{\tau_{\mathrm{int}}}{\operatorname{arg\,min}}
      [1-\mathcal F(\tau_{\mathrm{int}})],
    \label{eq:amp_optimal_time}\\
    (1-\mathcal F)_{\min}
    &=1-\mathcal F(\tau_{\mathrm{int}}^{\mathrm{opt}}).
    \label{eq:amp_minimum_infidelity}
\end{align}
At vanishing residual tunneling, $t_c=0$, the shot-noise limited infidelity instead decreases monotonically, so there is no finite optimum. 
Equation~\eqref{eq:infidelity_tdep_gen} is an analytical estimate for weak residual tunneling;
nevertheless,  Eq.~\eqref{eq:infidelity_count_statistics} provides the numerical description at general residual tunneling, $t_c$. 
We next examine how additional noise changes the current distributions and this competition.

\subsection{Readout error affected by instrumental noise and QPC charge noise}
\label{sec:chargequbitextranoise}
%
The preceding subsections summarize the QMQ description of charge-qubit readout and its intrinsic measurement back-action, following Ref.~\cite{svastits_2026_ReadoutSweetSpots}.
We now extend this framework to include instrumental noise coming from the amplifier and detector in the classical readout circuit, and 
slow (quasistatic) charge noise that affects the transmission of the QPC.
We investigate how these additional noise sources affect the measurement rate, readout infidelity, and optimal integration time.

%
\subsubsection{Instrumental noise}
\label{sec:amp_noise}
\label{sec:chargeq_charge_sensor_noise}
%
\begin{figure*}[t]
    \centering
    \includegraphics[width=\linewidth]{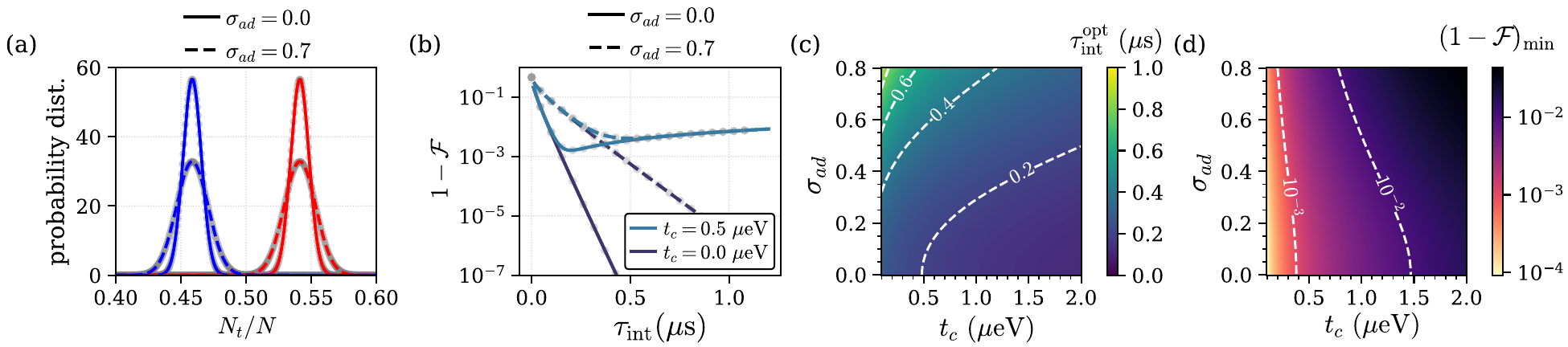}
    \caption{
    Effect of instrumental noise on charge-qubit readout.
    (a) Gaussian probability distribution, $P_r(N_t/N)$ $=\mathcal{G}(x; \mu_r, \sigma_{\mathrm{eff}, ad}^2)$ of the transmission ratio for initial states $\ket{g}$ (blue) and $\ket{e}$ (red), at residual tunneling, $t_c=0.0\, \mu \mathrm{eV}$ and $N=5000$.
    Solid and dashed curves correspond to $\sigma_{ad}=0.0$ and $0.7$, respectively.
    (b) Readout infidelity versus integration time for $t_c=0$ (purple) and   $t_c = 0.5\,\mu\mathrm{eV}$ (blue), with the same line-style convention.
    Grey dots in (a) and (b) show numerical results; colored curves show analytical estimates.
    Analytic estimation obtained from Eq.~\eqref{eq:infidelity_tdep_gen} with updated measurement rate in Eq.~\eqref{eq:meas_rate_DA}.
    (c) Optimal integration time, Eq.~\eqref{eq:amp_optimal_time} and (d) minimum infidelity, Eq.~\eqref{eq:amp_minimum_infidelity} as functions of residual tunneling and instrumental noise strength, obtained from the analytical estimate.
    For $N_t/N$ transmission the standard deviation of intrinsic shot noise, $\sigma_s/\sqrt{N} \simeq 0.5 $ obtained from Eq.~\eqref{eq:sigma_noiseless}.
    }
    \label{fig.amp_noise}
\end{figure*}

In addition to amplifying the QPC current signal, the classical readout circuit introduces \cite{Vigneau2023, Curry2019CryogenicAmplifiers} fluctuations beyond the intrinsic shot noise.
We model the instrumental noise originating from the amplifier and detector as independent, zero-mean Gaussian contributions, uncorrelated with the QPC counting process.

For a readout shot with current gain $G>0$, the measured current is
\begin{equation}
    I^{\mathrm{out}}_{\mathrm{amp}}(\tau_{\mathrm{int}})
    =\frac{e}{\tau_{\mathrm{int}}}
      \left[GN_t+\sqrt N(\sigma_a Y+\sigma_d Z)\right],
    \label{eq:amp_current_full}
\end{equation}
where $Y$ and $Z$ are independent standard normal random variables. 
Here, $e\,\sigma_d/\Delta\tau$ and $e\,\sigma_a/\Delta\tau$ are the standard deviations of the noisy current originating from the detector and amplifier, respectively, averaged over one indirect measurement time, $\Delta\tau=\tau_{\mathrm{int}}/N$, where $\sigma_d$ and $\sigma_a$ are expressed in electron-count units.
Terms at the right hand side of Eq.~\eqref{eq:amp_current_full} are interpreted as follows.
The QPC current, including its intrinsic shot-noise fluctuations, is first amplified by a gain factor $G$ (first term $GN_t$).
During amplification, the amplifier adds its own noise to the amplified signal (second term, $\sqrt{N} \sigma_a Y$).
The detector subsequently measures this amplified, noisy current and introduces additional fluctuations through the detection process (third term, $\sqrt{N} \sigma_d Z$).

These instrumental noise contributions introduce additional fluctuations in the measured QPC current, broadening the count probability distribution in Eq.~\eqref{eq:charge_count_probability} obtained from the shot-noise limited QMQ model. 
Assuming the Gaussian nature of noises as in Eq.~\eqref{eq:amp_current_full}, the resulting current distribution for an initial qubit state \(\ket{r}\), with \(r\in\{e,g\}\), is given by the convolution
\begin{equation}
    P_r^{ad}(I)
    =
    \int_{-\infty}^{\infty}
    dI'\,
    P_r(I')\,
    \mathcal G\left(I-I';0, \frac{e^2}{\tau^2_{\mathrm{int}}} N\sigma_{ad}^2\right).
    \label{eq:pr_DA}
\end{equation}
Here, \(P_r(I)\) is the shot-noise-limited distribution of the time-averaged QPC current defined in Eq.~\eqref{eq:current_noiseless}, determined by the electron-count probability distribution in Eq.~\eqref{eq:charge_count_probability}. 
In Eq.~\eqref{eq:pr_DA}, the quantity $I= I^{\mathrm{out}}_{\mathrm{amp}} /G $ is the QPC-referred current.
Accordingly, the Gaussian kernel incorporates the input-referred instrumental noise, characterized by the variance per indirect measurement,
\begin{equation}
\sigma_{ad}^2
=
\frac{\sigma_a^2+\sigma_d^2}{G^2}.
\end{equation}
After \(N\) indirect measurements, these fluctuations contribute an \emph{accumulated instrumental noise variance}, \(N\sigma_{ad}^2\) in electron-count units, which is converted into current variance by the factor \(e^2/\tau_{\mathrm{int}}^2\). Thus, the convolution accounts for the instrumental noise that adds to the intrinsic QPC shot noise already incorporated in the QMQ model.

For analytical expressions for the readout infidelity, we now focus on vanishing residual tunneling, $t_c=0$. 
For $N \gg 1$ the Gaussian distribution, $\mathcal{G}(x; \mu_r, \sigma_s^2)$ in Eq.~\eqref{eq:pdf_noiless} remains Gaussian after convolution, $\mathcal{G}(x; \mu_r, \sigma_{\mathrm{eff}, ad}^2)$ with mean $\mu_r$ and the effective electron-count variance, $\sigma_{\mathrm{eff}, ad}^2$ in the presence of detector–amplifier noise as,
\begin{equation}
    \sigma_{\mathrm{eff}, ad}^2
    =\sigma_s^2+N\sigma_{ad}^2
    =N[p_r(1-p_r)+\sigma_{ad}^2].
    \label{eq:amp_effective_variance}
\end{equation} 
Consequently, both the intrinsic shot-noise variance, $\sigma_s^2 \approx N/4$ and the accumulated instrumental noise variance, $N\sigma_{ad}^2$ scale linearly with \(N\).
The two count probability distributions, $P_e(N_t, N)$ and $P_g(N_t, N)$ retain the same variance, $\sigma_{\mathrm{eff}, ad}^2$ and remain mirrored to each other about the transmission count $N/2$, as illustrated in Fig.~\ref{fig.amp_noise}(a). 
Replacing $\sigma_s$ by $\sigma_{\mathrm{eff}, ad}$ in Eq.~\eqref{eq:cdf_noiseless} thus gives the infidelity,
\begin{equation}
    1-\mathcal F\approx
    1-\Phi\!\left(
      \frac{\mu_e-N/2}{\sqrt{\sigma_{\mathrm{eff}, ad}^2}}\right).
    \label{eq:infidelity_amp_noise}
\end{equation}
Thus the corresponding measurement rate is
\begin{align}
    \Gamma_{\rm m}^{ad}
    &=\frac{1}{2N\Delta\tau}
      \left(\frac{\mu_e-N/2}{\sigma_{\mathrm{eff}, ad}}\right)^2
      \nonumber\\
    &=\frac{1}{2\Delta\tau}
      \frac{\Delta p^2}{1-\Delta p^2+4\sigma_{ad}^2}
      \nonumber\\
    &\approx\frac{\Gamma_{\rm m}}{1+4\sigma_{ad}^2},
    \label{eq:meas_rate_DA}
\end{align}
where the last line uses the weak-measurement expression \eqref{eq:meas_rate}. 
Both variance contributions scale linearly with $N$, so $\Gamma_{\rm m}^{ad}$ is independent of integration time. 
Thus, infidelity at the vanishing residual tunneling, $t_c=0$, can be written as
\begin{equation}
    1-\mathcal F\approx
    1-\Phi\!\left(\sqrt{2\Gamma_{\rm m}^{ad}\tau_{\mathrm{int}}}\right).
    \label{eq:infidelity_DA_zero_t}
\end{equation}

Hence, instrumental noise slows down the decrease of the infidelity with increasing integration time. This can be interpreted as the consequence of an additional instrumental component $\sigma_{ad}/\sqrt N$ of the standard deviation of the transmission ratio.
For long integration time, the readout infidelity approaches zero.
Hence, instrumental noise does not create a finite error floor, unlike charge noise that we treat in the next subsection.

For weak interdot residual tunneling, $t_c$, we estimate the infidelity using Eq.~\eqref{eq:infidelity_tdep_gen} with \(\Gamma_{\rm m}\rightarrow\Gamma_{\rm m}^{ad}\), while keeping the relaxation rate \(\Gamma_{\mathrm{rel}}\) unchanged. Since detector–amplifier noise affects only the classical measurement record, it does not modify the underlying QMQ dynamics responsible for relaxation. This rate substitution approximates the full convolution calculation.

Figures~\ref{fig.amp_noise}(c) and \ref{fig.amp_noise}(d) show the optimal integration time and minimum infidelity defined in Eqs.~\eqref{eq:amp_optimal_time} and \eqref{eq:amp_minimum_infidelity}.
In the parameter regime shown, increasing $\sigma_{ad}$ slows charge discrimination, shifting the optimum towards longer integration times and raising the minimum infidelity, whereas increasing residual tunneling strengthens relaxation, shortening the optimal integration time and increasing the minimum infidelity.
Within the weak residual tunneling approximation, $t_c \ll \epsilon$, this competition is governed by
\begin{equation}
    \lambda = \frac{\Gamma_{\mathrm{rel}}}{\Gamma_{\rm m}^{ad}}
    \approx \frac{1.42 \,t_c^2(1+4\sigma_{ad}^2)}{\epsilon^2}
    \label{eq:chrageq_rel_mes_ratio}
\end{equation}
when the remaining parameters are fixed.
In fact, $(1-\mathcal{F})_{\mathrm{min}}$, which is defined as a function of the two rates $\Gamma_\mathrm{rel}$ and $\Gamma_\mathrm{m}^{ad}$, depends only on their ratio $\lambda$, and
$(1-\mathcal{F})_{\mathrm{min}}$ is a strictly monotonically increasing function of $\lambda$, with $(1-\mathcal{F})_{\mathrm{min}}(\lambda = 0) = 0$ and
$(1-\mathcal{F})_{\mathrm{min}}(\lambda \to \infty) = 1/2$.
The variation along the residual tunneling, $t_c$ direction in Fig.~\ref{fig.amp_noise}(d) highlights the importance of suppressing residual tunneling to achieve low readout infidelity.
Device engineering to suppress residual tunneling and improvements to the readout electronics therefore address complementary requirements: limiting measurement back-action and acquiring sufficient information within a short integration time.
The maps include only $t_c>0$; at $t_c=0$, the infidelity decreases monotonically with increasing integration time, i.e., optimal readout with zero infidelity is reached at infinite integration time, within this noise model.

\begin{figure*}[t]
    \centering
    \includegraphics[width=\linewidth]{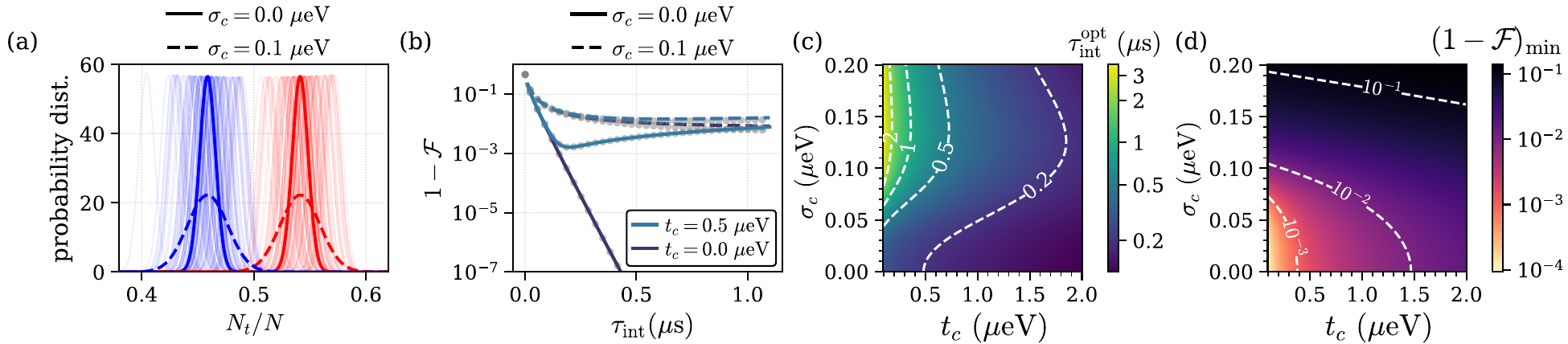}
    \caption{
    Effect of charge noise on charge-qubit readout.
    (a) Transmission-ratio probability distribution $P_r(N_t/N)$, for initial states $\ket{g}$ (blue) and $\ket{e}$ (red), with $t_c=0.0\,\mu$eV and $N=5000$. 
    Semi-transparent curves show distributions for specific noise realizations where $\xi$ is drawn from a distribution of standard deviation $\sigma_c=0.1~\mu\mathrm{eV}$.
    Blue and red dashed curves show the noise-averaged probability distributions, Eq.~\eqref{eq:charge_noise_gaussian}; solid curves show the shot-noise-limited count probability distributions in Eq.~\eqref{eq:pdf_noiless}, i.e., for $\sigma_c=0.0\,\mu$eV. 
    (b) Readout infidelity versus integration time for residual tunneling values $t_c=0.0\,\mu$eV (purple) and $t_c = 0.5~\mu\mathrm{eV}$ (blue). 
    Solid and dashed curves correspond to $\sigma_c=0.0\,\mu$eV and $\sigma_c = 0.1~\mu\mathrm{eV}$, respectively. 
    Colored curves show analytical estimates and grey dots show numerical
    results.
    (c) Optimal integration time and (d) minimum infidelity as functions of residual tunneling $t_c$ and charge-noise strength $\sigma_c$, obtained from the analytical estimate.
    }
    \label{fig.ch_noise}
\end{figure*}
%

\subsubsection{Quasistatic charge noise affecting the QPC transmission}
\label{sec:charge_noise_model}

Low-frequency fluctuations in the electrostatic environment of the QPC represent charge noise, with $1/f$-type power spectral density, which is often treated using a quasistatic model \cite{Struck2020SpinNoise, Connors2022}.
Such electrostatic fluctuations modify the height of the QPC's potential barrier, which we take into account in the QMQ model as a fluctuation of the system-meter coupling. 
We describe this noise with a quasistatic model, i.e., by a small random offset $\xi \ll \gamma$ of the meter tunneling amplitude $\gamma$, drawn from a zero-mean Gaussian distribution $\mathcal G(\xi;0,\sigma_c^2)$:
\begin{equation}
    \gamma\longrightarrow\gamma'=\gamma+\xi.
    \label{eq:gamma_noisy}
\end{equation}
The offset $\xi$ is assumed to be static throughout each readout shot, and it varies between successive shots.
The quasistatic approximation requires a noise correlation time longer than $\tau_{\mathrm{int}}$. 

For weak interdot residual tunneling, $t_c$, the current statistics are obtained by evaluating the QMQ measurement operators at a fixed noise realization \(\xi\). The resulting current distribution, averaged over independent shots, is
\begin{equation}
\label{eq:noiseaveragedPofI}
    P_r^{c}(I)
    =
    \int_{-\infty}^{\infty}
    P_r(I\mid\xi)\,
    \mathcal G(\xi; 0, \sigma_c^2) \,
    d\xi,
\end{equation}
where \(P_r(I\mid\xi)\) denotes the distribution of the time-averaged QPC current \(I^{\mathrm{out}}(\tau_{\mathrm{int}})\) for an initial state \(\ket{r}\), with \(r\in\{e,g\}\), at fixed \(\xi\). The fluctuation remains constant throughout the \(N\) indirect measurements and varies between successive shots. 

As we show below, charge noise leads to the broadening of the electron-count distributions $P_r(N_t,N)$. 
To describe this broadening analytically, we again focus on vanishing residual tunneling, $t_c=0$.
For each shot, the current is set by the transmission
probabilities
\begin{align}
    p'_e(\xi)
    &=\sin^2\!\left[\frac{(\gamma+\xi)\Delta\tau}{\hbar}\right]
      \approx p_e+A\xi,\nonumber\\
    p'_g(\xi)
    &=\sin^2\!\left[\frac{(\gamma-\delta\gamma+\xi)\Delta\tau}{\hbar}\right]
      \approx p_g+A\xi,
    \label{eq:pe_noisy}
\end{align}
where $p_{e/g}$ are given by Eq.~\eqref{eq:pe_pg_noiseless} and
\begin{equation}
    A \approx \frac{\Delta\tau}{\hbar}.
    \label{eq:A_factor}
\end{equation}
To derive Eqs.~\eqref{eq:pe_noisy} and \eqref{eq:A_factor}, we used the conditions Eq.~\eqref{eq:measurement_time_step} and $\delta \gamma \ll \gamma$.
The linearization in Eq.~\eqref{eq:pe_noisy} is accurate if $\sigma_c\Delta\tau/\hbar\ll1$.

For $N \gg 1$, 
the count probability distributions are well approximated by Gaussians, 
with mean \(\mu_r+NA\xi\) and  shot-noise variance \(\sigma_s^2\) unaffected by charge noise, up to leading order in the fluctuation.
Within this approximation, relating the continuous electron-count variable to the current through $x=\tau_{\mathrm{int}}I/e$ and  averaging over $\xi$ the count-probability distribution gives
\begin{align}
    P_r^c(x) 
    &=\int_{-\infty}^{\infty}
        \mathcal G(x;\mu_r+NA\xi,\sigma_s^2)\,
        \mathcal G(\xi;0,\sigma_c^2)\,
        d\xi
      \nonumber\\
        &= \mathcal G(x;\mu_r,\sigma^2_{\mathrm{eff}, c})\, ,
    \label{eq:charge_noise_gaussian}
\end{align}
with the effective electron-count variance in the presence of quasistatic charge noise,
\begin{equation}
    \sigma^2_{\mathrm{eff}, c}=\sigma_s^2+(NA\sigma_c)^2.
    \label{eq:sigma_prime}
\end{equation}
The mean of $x$ remains $\mu_r$ to the retained order, while the variance of $x$ acquires a term proportional to $N^2$. 

Thus, individual shots retain narrow distributions with fluctuating centers, whereas averaging over these shots produces the broadened densities shown as dashed lines in Fig.~\ref{fig.ch_noise}(a). 
These features arise from an offset in the transmission probability that is common for each indirect measurement within a given shot, and changes randomly between subsequent shots.

Within this approximation, the averaged Gaussian probability distributions $P_r^c(x)$ for initial states $\ket{r} \in \{\ket{e}, \ket{g}\}$ remain the mirrored partners of each other with respect to the mirror point $N/2$. 
Substituting $\sigma_s\rightarrow\sigma_{\mathrm{eff}, c}$ in Eq.~\eqref{eq:cdf_noiseless} gives the infidelity in the vanishing residual tunneling limit, $t_c=0$, as 
\begin{equation}
    1-\mathcal F\approx
    1-\Phi\!\left(\frac{\mu_e-N/2}{\sigma_{\mathrm{eff}, c}}\right).
    \label{eq:charge_noise_cdf}
\end{equation}
We express above result in terms of the shot-noise-limited measurement rate in Eq.~\eqref{eq:meas_rate} as,
\begin{equation}
    1-\mathcal F\approx
    1-\Phi\!\left(
      \sqrt{2  \Gamma_m
      \frac{\Delta\tau\, \tau_{\mathrm{int}}}{\Delta\tau + 4  A^2 \, \sigma_c^2 \, \tau_{\mathrm{int}}}}\right).
    \label{eq:infidelity_chnoise}
\end{equation}

In the weak-measurement regime $\delta\gamma\Delta\tau/\hbar\ll1$, the asymptotic error floor simplifies to
\begin{equation}
    (1-\mathcal F)_{\mathrm{floor}}\approx 1-\Phi\!\left(\frac{\delta\gamma}{2\sigma_c}\right).
    \label{eq:charge_noise_floor}
\end{equation}
The floor is therefore controlled by the ratio of the charge-sensitive coupling $\delta\gamma$ to the standard deviation of quasistatic noise $\sigma_c$, and cannot be reduced by extending the integration time while the noise remains quasistatic. 
At vanishingly small residual tunneling, $t_c=0$, the infidelity approaches this floor monotonically and has no finite optimal integration time.

For weak residual tunneling, measurement-induced relaxation competes with information acquisition. However, the relaxation rate \(\Gamma_{\mathrm{rel}}\) in Eq.~\eqref{eq:rel_rate} remains unchanged under the quasistatic fluctuation in Eq.~\eqref{eq:gamma_noisy}. 
This follows from $[\hat H_{\rm m}, \hat H_{\rm{charge}}+\hat H^c_{\mathrm{int}}]=0$.
The fluctuation $\gamma\rightarrow\gamma+\xi$ therefore generates a commuting meter rotation that disappears upon tracing out the meter, leaving the unconditional qubit evolution unchanged at fixed $\Delta\tau$ and $\delta\gamma$.
Thus, charge noise modifies the current statistics and effective measurement rate without altering the measurement-induced relaxation rate.

Figure~\ref{fig.ch_noise}(b) compares analytical and numerical results, showing a saturation of the infidelity for long integration time to an infidelity floor for $t_c=0.0 \, \mu\mathrm{eV}$ and $\sigma_c = 0.1\, \mu\mathrm{eV}$ (purple dashed line), and a finite-time infidelity minimum at nonzero residual tunneling $t_c = 0.5\, \mu\mathrm{eV}$ (blue lines).
Within the plotted parameter range, Fig.~\ref{fig.ch_noise}(c) shows that increasing $t_c$ shortens the optimal integration time because stronger measurement-induced relaxation limits the useful window for integration time.
Increasing $\sigma_c$ instead shifts the optimum towards longer integration times, most noticeably at weak residual tunneling.
Figure~\ref{fig.ch_noise}(d) shows that both residual tunneling and charge noise raise the minimum infidelity, but their relative importance depends on the operating regime.
At small $\sigma_c$, suppressing $t_c$ substantially reduces the minimum error.
As $\sigma_c$ increases, the error becomes increasingly controlled by the quasistatic-noise floor and less sensitive to further reductions in $t_c$.

\begin{figure}
    \centering
    \includegraphics[width=\linewidth]{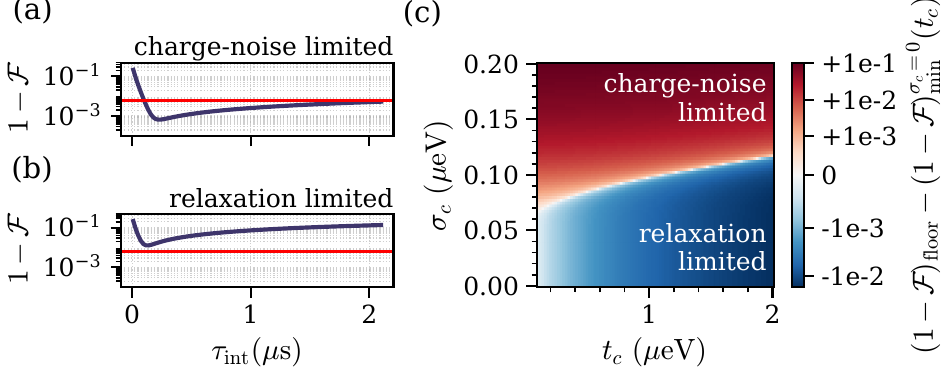}
    \caption{
    Charge-noise-limited and relaxation-limited regimes for charge-qubit readout.
    Analytic readout infidelity $1-\mathcal{F}$ as a function of the integration time $\tau_{\rm int}$ without charge noise ($\sigma_c = 0$) (Eq.~\eqref{eq:infidelity_tdep_gen}), for tunnel couplings (a)~$t_c = 0.3~\mu\mathrm{eV}$ and (b)~$t_c = 1.7~\mu\mathrm{eV}$. 
    The red horizontal line marks the charge-noise floor in Eq.~\eqref{eq:charge_noise_floor}, the $\tau_{\rm int}\to\infty$ limit of infidelity at $\sigma_c = 0.1~\mu\mathrm{eV}$.
    In (a) the floor lies above the minimum of the charge-noise-free graph, i.e., charge noise limits the readout. 
    In (b) the floor lies below that minimum, i.e., relaxation limits the readout quality.
    (c) Difference between the charge-noise floor and the noiseless minimum infidelity, $ \Delta = (1- \mathcal{F})_{\rm floor} - (1-\mathcal{F})_{\min}^{\sigma_c=0}(t_c)$, minimized over $\tau_{\rm int}$, on the $(t_c,\sigma_c)$ plane. 
    The color scale is signed-logarithmic, linear for $|\Delta| < 10^{-4}$ and centered (white) at $\Delta = 0$, where the floor equals the noiseless minimum. 
    Red regions ($\Delta > 0$) are charge-noise limited and blue regions ($\Delta < 0$) are relaxation limited.
    }
    \label{fig:chargeq_chargenoise_floor}
\end{figure}

To quantify this competition, we compare the charge-noise floor (see  Eq.~\eqref{eq:charge_noise_floor}) with the minimum readout infidelity attainable in the absence of charge noise (see Eq.~\eqref{eq:infidelity_tdep_gen}).
For example, in Fig.~\ref{fig:chargeq_chargenoise_floor}(a) we show that for $\sigma_c=0.1~\mu\mathrm{eV}$ and weak residual tunneling $t_c=0.3~\mu\mathrm{eV}$, the charge-noise floor (red line, from Eq.~\eqref{eq:charge_noise_floor}) exceeds the minimum infidelity set by measurement-induced relaxation (minimum of blue line based on Eq.~\eqref{eq:infidelity_tdep_gen}).
We call this case \emph{charge-noise-limited readout}, and the corresponding parameter range the \emph{charge-noise-limited regime}.
At stronger residual tunneling, e.g., the case $t_c=1.7~\mu\mathrm{eV}$ shown in Fig.~\ref{fig:chargeq_chargenoise_floor}(b), this hierarchy is reversed, and the readout becomes \emph{relaxation limited}.
Figure~\ref{fig:chargeq_chargenoise_floor}(c) maps out these two regimes in the $(t_c,\sigma_c)$ plane, with the crossover defined by the equality of the two error scales.
In the charge-noise-limited (relaxation-limited) regime, reducing $t_c$ ($\sigma_c$) does not yield significant improvement of the readout infidelity.

\subsubsection{Summary}

%
Instrumental noise and quasistatic QPC charge noise broaden the measured current distributions through distinct mechanisms. While instrumental noise contributes
a count variance proportional to $N$ (Eq.~\eqref{eq:amp_effective_variance}), quasistatic charge noise introduces an additional contribution proportional to $N^2$ (Eq.~\eqref{eq:sigma_prime}).
Consequently, the former reduces the measurement rate without producing a finite infidelity floor at vanishing residual tunneling, $t_c=0$, whereas the latter leads to a nonzero asymptotic infidelity.

Importantly, neither noise mechanism modifies the measurement-induced relaxation rate within the present QMQ model. Instrumental noise affects only the classical readout signal, while fluctuations of the bare QPC tunneling amplitude leave the unconditional qubit dynamics unchanged.
Thus, at finite residual tunneling, reduced signal distinguishability competes with the intrinsic measurement-induced relaxation, determining the optimal integration time and minimum achievable infidelity. 
These considerations provide the basis for analyzing spin-qubit readout in the following section.

In the absence of instrumental noise, readout infidelity is determined by the combination of measurement-induced relaxation and charge noise. We identified two distinct parameter regimes, the charge-noise-limited and the relaxation-limited regimes, where one of the two mechanisms dominate, and reducing the other mechanism does not improve the readout significantly. The diagram Fig.~\ref{fig:chargeq_chargenoise_floor}(c) illustrates these two regimes for vanishing instrumental noise; it is straightforward to generalize that for the case of finite instrumental noise $\sigma_{ad} > 0$.

\section{Spin-qubit readout in the presence of a micromagnet}
\label{sec:spin-qubit}

Spin-qubit readout in a two-electron DQD proceeds by converting spin information into distinguishable charge configurations using PSB \cite{Nurizzo2023}.
We consider the readout of a Loss-DiVincenzo spin qubit \cite{Loss1998}. 
In the setup in mind, the unknown spin is in the left dot, and a reference spin is in the right dot, as shown in Fig.~\ref{fig:spinqubit_dqd}(a). 
PSB then maps the two computational states to different charge configurations.
{We elaborate on this mapping later in this section.}
A nearby QPC, capacitively coupled to the right dot, distinguishes these charge configurations through the dependence of its transmission on the occupation of the right dot. 
The resulting current signal therefore provides information about the initial spin state.

We first extend the QMQ framework to spin-qubit readout in an inhomogeneous magnetic field induced by a micromagnet and introduce \emph{readout infidelity} and {\emph{leakage} as complementary figures of merit.
We then examine how residual tunneling opens relaxation and leakage channels that degrade charge discrimination.
Next, we analyze electrostatic-displacement-induced transitions between the 
spin states of the (1,1) charge configuration,
which can cause spin leakage even at vanishing residual tunneling while leaving the charge-readout infidelity largely unaffected.
We interpret the leakage dynamics using rate equations and summarize the underlying mechanisms and possible mitigation strategies.
Finally, we investigate the effects of instrumental noise and quasistatic QPC charge noise on spin-qubit readout.

\begin{figure}[t]
\centering
\includegraphics[width=\linewidth]{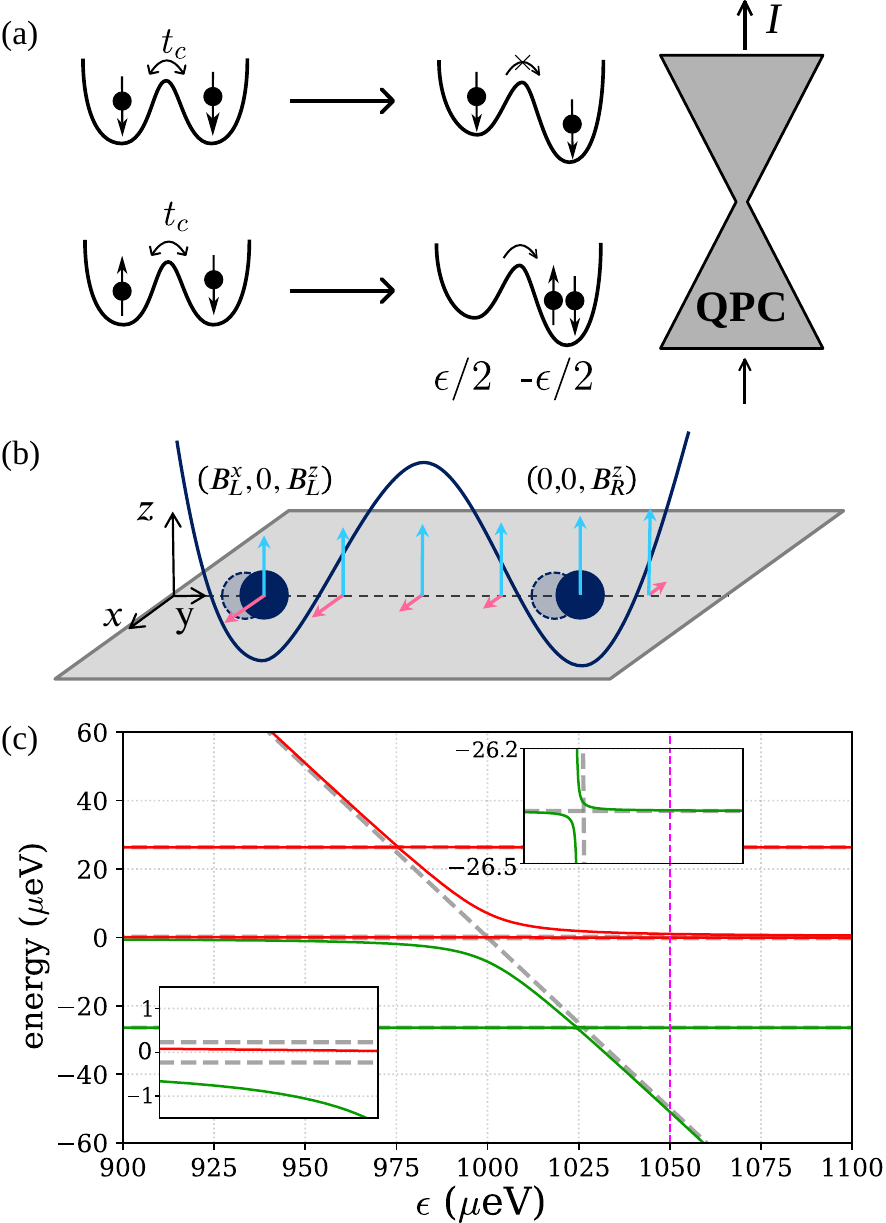}
\caption{
    Charge-sensing readout of a spin qubit in an inhomogeneous micromagnetic field.
    (a) Spin-to-charge conversion followed by QPC charge sensing:
    the blocked state $\ket{\dd}$ retains the $(1,1)$ charge configuration, whereas the unblocked state is converted to $\ket{S(0,2)}$.
    The QPC current distinguishes the resulting charge configurations.
    (b) Schematic of DQD geometry and local magnetic-field components.
    The $z$ axis is aligned with the quantization axis of the right dot, $\hat u_R$, so that $\mathbf B_R=(0,0,B_R^z)$ and $\mathbf B_L=(B_L^x,0,B_L^z)$.
    Blue and pink arrows indicate the $z$ and $x$ field components, respectively.
    Filled and hollow blue circles, respectively, indicate the orbital positions before and after electrostatic-displacement-induced by an electron passing through the QPC.
    (c) DQD energy spectrum versus detuning $\epsilon$ for residual tunneling $t_c= 5~\mu\mathrm{eV}$ (solid curves) and $t_c= 0$ (gray dashed curves) for the inhomogeneous fields discussed in Appendix \ref{app:micromagnet-rates}.
    The vertical magenta dashed line marks the readout point at     $\epsilon=1050~\mu\mathrm{eV}$.
    The left and right insets show, respectively, a zoomed-in view of the energy splitting between $\ket{\widetilde{\du}}$ and $\ket{\widetilde{\ud}}$, and the anti-crossing between $\ket{\widetilde{\dd}}$ and $\ket{\widetilde{S}(0,2)}$, with x-axis scales matched to the x-axis of the main figure.
    }
\label{fig:spinqubit_dqd}
\end{figure}

\subsection{QMQ model for spin-qubit readout}
\label{sec:QMQ_for_spinqubit}
We extend the QMQ model for the readout of a Loss-DiVincenzo spin qubit \cite{Loss1998} in a more general way compared to Ref.~\onlinecite{svastits_2026_ReadoutSweetSpots}.
We consider two electrons in a DQD; the left and right dots are denoted by $L$ and $R$.
The spin Hamiltonian is
\begin{align}
    \hat H_{\rm spin}
    =
    \hat H_{\rm on-site}
    +
    \hat H_{\rm tunneling}
    +
    \hat H_{\rm Zeeman}
    +
    \hat H_{\rm Coulomb}
    \label{eq:Hspin_parts}
\end{align}
where
\begin{subequations}
\begin{align}
    \hat H_{\rm on-site}
    &=
    \frac{\epsilon}{2}
    \sum_s
    \left(
    \hat n_{L,s}-\hat n_{R,s}
    \right),
    \\
    \hat H_{\rm tunneling}
    &=
    t_c\sum_s
    \left(
    \hat a^\dagger_{R,s}\hat a_{L,s}
    +
    \hat a^\dagger_{L,s}\hat a_{R,s}
    \right),
    \\
    \hat H_{\rm Coulomb}
    &=
    U
    \left(
    \hat n_{L,\uparrow}\hat n_{L,\downarrow}
    +
    \hat n_{R,\uparrow}\hat n_{R,\downarrow}
    \right).
\end{align}
\end{subequations}
Here $\hat a^\dagger_{q,s}$ creates an electron on dot $q\in\{L,R\}$ with spin $s\in\{\uparrow,\downarrow\}$, and $\hat n_{q,s}=\hat a^\dagger_{q,s}\hat a_{q,s}$. 
The spin-conserving tunneling $t_c$ serves as the residual tunneling; this is an important parameter whose nonzero value leads to readout errors. 
The Zeeman term is written as
\begin{align}
    \hat H_{\rm Zeeman}
    =
    \frac{1}{2}g\muB \left(\mathbf{B}_L\cdot \hat{\boldsymbol{\sigma}}_L
    +
    \mathbf{B}_R\cdot  \hat{\boldsymbol{\sigma}}_R\right).
    \label{eq:Hmicromagnet}
\end{align}
where we choose the Kramers basis in the two dots such that the tunneling Hamiltonian remains spin-conserving, and $\mathbf{B}_L$, $\mathbf{B}_R$ are the local magnetic fields in the two dots which include both the external magnetic field and the micromagnet stray field.
The inhomogeneity of the magnetic field is utilized for EDSR \cite{HuangHu2022SyntheticSOC}, but we will see that during readout it can cause adversary backaction effects. 

{The quantization axis in each dot is defined as $\hat u_q=\mathbf{B}_q/B_q$, where $B_q=|\mathbf B_q|$.} 
{ A global SU(2) rotation in this basis rotates both the quantization axis from an arbitrary lab frame, elaborated in Appendix \ref{app:micromagnet-rates}.
{Now on} the right dot {we choose $\hat u_R$} as the $z-$axis and define the $x-$axis such that {the quantization axis on the left dot $\hat u_L$ lies in the $x-z$ plane} as shown in Fig.~\ref{fig:spinqubit_dqd}(b),
\begin{align}
 \mathbf B_L = ({B}_L^x, 0, {B}_L^z), \qquad \mathbf B_R &= (0, 0, {B}_R^z) 
\label{eq:mu_mag_field}
\end{align}
The misalignment between the {quantization axes} is characterized by the angle
\begin{equation}
    \theta_{LR}
    = \arccos\!\left(
    \frac{\mathbf B_L\cdot\mathbf B_R}{B_L B_R}
    \right).
    \label{eq:magfield_angle}
\end{equation}
For the coordinate convention in Eq.~\eqref{eq:mu_mag_field} with $B_R^z>0$,
we have $B_L^z =B_L\cos\theta_{LR}$ and
$B_L^x = B_L\sin\theta_{LR}$.

The spin qubit Hamiltonian $\hat{H}_{\rm spin}$ in Eq.~\eqref{eq:Hspin_parts} is most natural to write in the six-dimensional two-electron subspace, spanned by the product basis,
\begin{align}
    \mathfrak B_{\rm prod} =
    \left(
    \ket{S(2,0)},
    \ket{\uparrow_{\rm L}\uparrow_{\rm R}},
    \ket{\downarrow_{\rm L}\uparrow_{\rm R}},
    \ket{\uparrow_{\rm L}\downarrow_{\rm R}}, \right. \nonumber \\
    \ket{\downarrow_{\rm L}\downarrow_{\rm R}},
    \left.
    \ket{S(0,2)}
    \right),
    \label{eq:spin_basis_prod}
\end{align}
where the basis states are expressed as, e.g., $\ket{\downarrow_L\downarrow_R} = \hat{a}^\dagger_{L, \downarrow}\hat{a}^\dagger_{R, \downarrow}\ket{0}$.
In the residual-tunneling limit, $t_c \rightarrow 0$, the energy eigenbasis is denoted by
\begin{equation}
    \mathfrak B =
    \left(
    \ket{S(2,0)},
    \ket{\uu},
    \ket{\du},
    \ket{\ud},
    \ket{\dd},
    \ket{S(0,2)}
    \right),
    \label{eq:spin_eigenbasis_t0}
\end{equation}
which can be obtained by an appropriate unitary rotation to the spin Hamiltonian in Eq.~\eqref{eq:Hspin_parts}.
Here, the spin labels $\uparrow$ and $\downarrow$ refer to eigenstates of the local Zeeman terms.  

Furthermore, we denote the energy eigenstates of $\hat{H}_\mathrm{spin}$, for nonzero residual tunneling $t_c > 0$, with a tilde symbol:
\begin{equation}
    \widetilde{\mathfrak B}
    =
    \left(
    \ket{\widetilde S(2,0)},
    \ket{\widetilde{\uparrow\uparrow}},
    \ket{\widetilde{\downarrow\uparrow}},
    \ket{\widetilde{\uparrow\downarrow}},
    \ket{\widetilde{\downarrow\downarrow}},
    \ket{\widetilde S(0,2)}
    \right).
\label{eq:spin_eigenbasis_t}
\end{equation}
This notation, which identifies states of the two bases $\mathfrak B$ and $\widetilde{\mathfrak B}$, makes sense for parameter values where each state in the latter is close to a state in the former. This holds for the following case of our interest, exemplified by the magenta dashed line in Fig.~\ref{fig:spinqubit_dqd}(c): we will focus on charge sensing performed at $\epsilon > U$, with the system tuned away from the singlet-singlet and singlet-triplet anticrossings, and we assume that the exchange interaction has a weak effect, i.e.,  $2t_c^2/(\epsilon-U) \ll g \muB |B_L-B_R|$. 
Then the effect of a small but nonzero $t_c$ on the energy eigenstates is indeed perturbative. 
In fact, we will exploit this to derive perturbative analytical formulas for transitions rates.  

In our envisioned setup, shown in Fig.~\ref{fig:spinqubit_dqd}(a), the unknown spin to be measured is in the left dot, and the spin {in the right} dot is used as a reference spin.
Hence, the readout task is to discriminate the states $\ket{\widetilde{\uparrow \downarrow}}$ and
$\ket{\widetilde{\downarrow \downarrow}}$.
The PSB maps the computational basis states according to $\ket{\widetilde{\uparrow\downarrow}} \rightarrow \ket{\widetilde S(0, 2)}$, $\ket{\widetilde{\downarrow\downarrow}} \rightarrow \ket{\widetilde{\downarrow\downarrow}}$, if the applied detuning pulse (e.g., from $\epsilon = 900\, \mu\mathrm{eV}$ to $\epsilon = 1050\, \mu\mathrm{eV}$ in the level diagram of Fig.~\ref{fig:spinqubit_dqd}(c)) is diabatic across the 
$\ket{\widetilde{\downarrow\downarrow}}-\ket{\widetilde S(0,2)}$ 
anticrossing \cite{Kelly2026identification}. 
For concreteness, from now on we assume perfect diabatic state mapping. 
We acknowledge that reaching high-fidelity state mapping is a nontrivial optimization problem \cite{Ventura-Meinersen2025Optimization, Fehse2023StateTransfer} beyond the scope of our work. 
We also highlight the fact that all considerations below remain valid for the special case of perfect adiabatic state mapping as well.

After the PSB detuning sweep and the corresponding state mapping, the computational subspace consists of the two lowest energy eigenstates,
\begin{equation}
    \mathcal H_{\rm comp}
    =
    \left\{\ket{\widetilde{\downarrow\downarrow}},\ket{\widetilde S(0, 2)}\right\}.
    \label{eq:comp_subspace}
\end{equation}
The remaining states span the leakage subspace,
\begin{align}
    \mathcal H_{\rm leak}
    =\left\{
    \ket{\widetilde S(2,0)},
    \ket{\widetilde{\uparrow\uparrow}},
    \ket{\widetilde{\downarrow\uparrow}},
    \ket{\widetilde{\uparrow\downarrow}}
    \right\}.
    \label{eq:leakage_subspace} 
\end{align}

The QPC is again represented by a meter qubit Hamiltonian {$\hat H_{\rm m}$} as stated for the charge qubit case in Eq.~\eqref{eq:H_meter_c}. 
The charge-sensitive part of the QPC--DQD interaction is
\begin{align}
    \hat H_{\rm int}^{(0)}
    =
    -\delta\gamma
    \dyad{S(0,2)}
    \otimes \hat \tau_x .
    \label{eq:Hint_charge_spin}
\end{align}
As in the charge qubit case, this effective Hamiltonian captures how capacitive coupling between the QPC and DQD electrons lowers the QPC transmission probability when both DQD electrons occupy the right dot. This effect is discussed in more detail in App.~\ref{app:H-int-delta-explanation}.

In a device equipped with a micromagnet, a passing QPC electron can also perturb the local magnetic fields felt by the two DQD electrons, by displacing them via the repulsive Coulomb force in the inhomogeneous magnetic field. We therefore write the interaction Hamiltonian in the more general form
\begin{align}
\hat H_{\rm int}
=& \hat H_{\rm int}^{(0)} + \hat H^{\delta}_{\rm int}.
\label{eq:Hint_full_spin}
\end{align}
where, the second term describe 
\emph{sensor-induced magnetic field perturbations},
\begin{equation}
    \hat H^{\delta}_{\rm int} = 
    \frac{1}{2} \kappa g \muB \left(
    \delta\mathbf{ B}_L \cdot \hat{\boldsymbol{\sigma}}_L
    +
    \delta\mathbf{ B}_R \cdot \hat{\boldsymbol{\sigma}}_R
    \right) \otimes \hat\tau_x ,
    \label{eq:ham_esd}
\end{equation}
where $\delta \bm B_{L/R}$ is the magnetic field perturbation.
The dimensionless parameter $\kappa$ sets the scale of the interaction and accounts for the distinction between the effective coupling strength and the capacitive coupling itself.
The origin of $\kappa$ is explained in greater detail in App.~\ref{app:esd-electrostatics}.
The same interaction form can also describe spin-orbit-mediated $g$-tensor modulation \cite{Crippa2018ElectricalQubits}, as considered in Ref.~\onlinecite{svastits_2026_ReadoutSweetSpots}.

The full system-meter Hamiltonian during one indirect measurement is therefore,
\begin{align}
\hat H_{\rm tot}
=
\hat H_{\rm spin}
+
\hat H_{\rm m}
+
\hat H_{\rm int}.
\label{eq:Htot_spin}
\end{align}
As in the charge-qubit case, according to the QMQ model, the meter is initialized in $\ket{B}$, evolved for a time $\Delta\tau = \tau_{\rm{int}}/N$, and projectively measured in the $\{\ket{B},\ket{T}\}$ basis.

For spin-qubit calculation we used \cite{svastits_2026_ReadoutSweetSpots} the following experimentally motivated \cite{HarveyCollard2018Latching,Blumoff2022,Nurizzo2023} parameters,
\begin{subequations}    
\begin{align}
    U = &1000 ~\mu\rm{eV},\\
    \epsilon = &1050 \, \mu\rm{eV}
\end{align}
\end{subequations}
along with the values of $\gamma$, $\delta\gamma$, and $\Delta\tau$ as stated in Eq.~\eqref{eq:chargequbit-parameters} for the charge-qubit case. 
We use micromagnet-induced magnetic field values inspired by the experiment of Ref.~\onlinecite{Unseld2025}; values are quoted in App.~\ref{app:micromagnet-rates}.

Repeating this indirect measurement $N$ times and applying binary inference with the threshold transmission ratio $k_c = 1/2$ defines the measurement operations $\mathcal M_\uparrow \leftrightarrow \mathcal{M}_g$ and $\mathcal M_\downarrow \leftrightarrow \mathcal{M}_e$, constructed as in Eq.~\eqref{eq:M_from_transfer}.
The subscripts $\uparrow$ and $\downarrow$ indicate the inferred value of the unknown spin, in our case, on the left dot.
These measurement operations are used to calculate the figures of merit discussed below.
%
%

\subsection{Figures of merit for spin qubit readout}
\label{subsec:merit_spin_qubit}
The readout setup introduced above leads to different types of transitions, which we show in Sec.~\ref{subsec:leakage_definition}. Some transitions degrade readout fidelity. 
Others induce leakage out of the computational subspace.
Interestingly, as we show below, certain leakage transitions do not contribute to readout infidelity. However, such transitions can still lead to strong adversary effects, e.g., if the readout is mid-circuit, or if subsequent shots in the quantum computer are carried out with a leakage-blind reset procedure.

Consequently, we characterize spin-qubit readout using the readout infidelity and leakage.
The infidelity in Eq.~\eqref{eq:infidelity} quantifies the probability of assigning the wrong classical outcome, with $|g\rangle$ and $|e\rangle$ replaced by the two energy eigenstates $\ket{\widetilde{S}(0,2)}$ and $\ket{\widetilde{\downarrow\downarrow}}$ to be distinguished after PSB.
Leakage quantifies population transferred outside the intended readout subspace in Eq.~\eqref{eq:comp_subspace}.
These two quantities describe different aspects of the measurement: a spin transition can produce leakage while preserving the charge configuration detected by the QPC.
We therefore evaluate the charge-discrimination error together with the population transferred into the leakage subspace.

\paragraph*{Leakage--}
In spin qubits, the Hilbert space contains additional spin and charge states beyond the intended two-state readout subspace specified in Eq.~\eqref{eq:comp_subspace}. 
Measurement-induced transitions into these higher-energy states in Eq.~\eqref{eq:leakage_subspace} therefore constitute leakage and represent a distinct form of readout back-action. 

For a premeasurement state $\rho_{\rm pre}$ inside the computational subspace, the unconditional post-measurement state is
\begin{align}
    \rho_{\rm post}
    =
    \mathcal M[\rho_{\rm pre}]
    =
    \mathcal M_\downarrow[\rho_{\rm pre}]
    +
    \mathcal M_\uparrow[\rho_{\rm pre}].
\end{align}
The leakage probability is then defined as
\begin{align}
    \mathcal L(\rho_{\rm pre})
    =
    {\rm Tr}
    \left[
    \hat P_{\rm leak}
    \mathcal M[\rho_{\rm pre}]
    \right],
    \label{eq:leakage_definition}
\end{align}
where
\begin{align}
    \hat P_{\rm leak}
    =
    \hat{\mathbb I}
    -
     \dyad{\widetilde S(0,2)}
    -
    \dyad{\ddt}.
    \label{eq:Pleak}
\end{align}
This quantity is the measure of the population transferred outside the intended readout subspace, independent of the classical readout outcome.

\subsection{Leakage caused by the charge sensor}
\label{subsec:leakage_definition}
We now examine how charge-sensor backaction affects readout infidelity and leakage.
We first consider transitions induced by residual interdot tunneling $t_c$, similar to the transitions discussed for the charge qubit.
We then show that electrostatic displacement of the dot orbitals can also induce spin transitions in the presence of an inhomogeneous magnetic field.
For each mechanism, we discuss the leakage dynamics together with the infidelity.
We subsequently show that these mechanisms are well described by a $5\times 5$ rate equation for the eigenstate populations of $\hat{H}_{\rm spin}$, while excluding the $\ket{\widetilde{S}(2,0)}$ state since it lies at a much higher energy.
Finally, we summarize the error mechanisms and discuss possible mitigation strategies.

\subsubsection{Residual-tunneling-induced leakage}
\label{subsec:rotated_basis}

\begin{figure}[t]
    \centering
    \includegraphics[width=\linewidth]{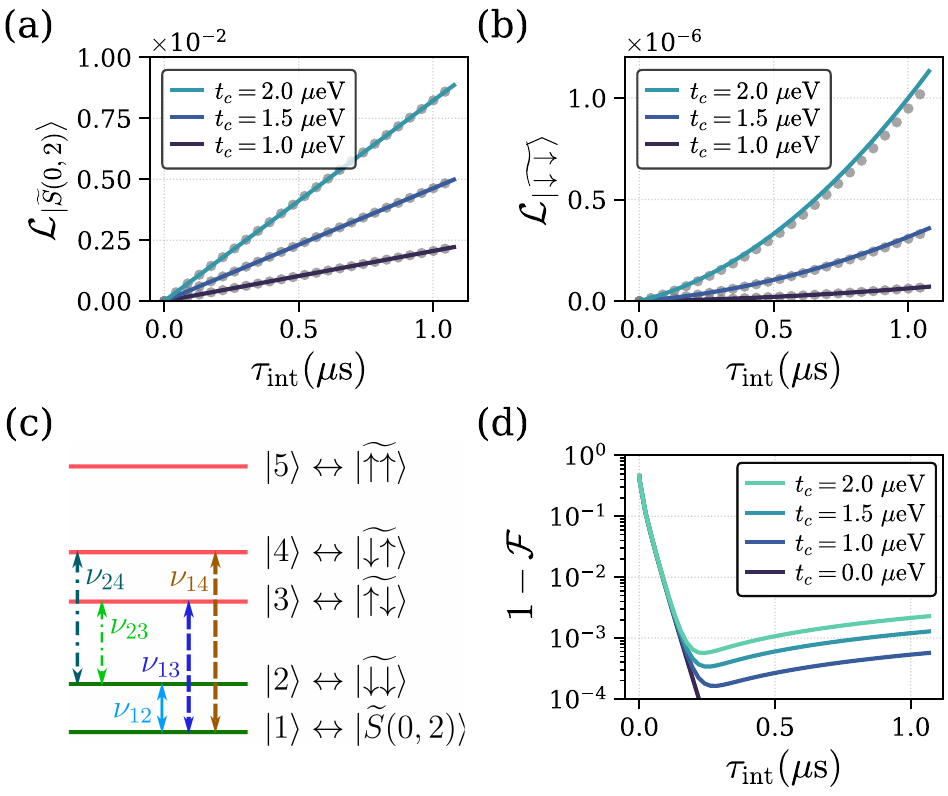}
    \caption{Residual-tunneling-induced back-action during spin-qubit readout.
    Leakage versus integration time $\tau_{\rm int}$ for the initial states (a) $\ket{\widetilde S(0,2)}$ and (b) $\ket{\ddt}$, for the residual tunnel couplings indicated in the legends.
    Gray dots show QMQ simulation results, and solid curves show the rate-equation results of Eqs.~\eqref{eq:tunnelingSleakage} and~\eqref{eq:tunnelingdowndownleakage}.
    (c) Dominant QPC-induced transitions between dressed DQD eigenstates.
    Green and red levels denote the computational and leakage subspaces, respectively.
    The channel $\nu_{12}$ connects the two computational states, $\nu_{13}$, $\nu_{14}$, and $\nu_{15}$ connect $\ket{\widetilde S(0,2)}$ to the leakage states, and $\nu_{23}$ and $\nu_{24}$ connect $\ket{\ddt}$ directly to the leakage states.
    (d) Readout infidelity for weak residual tunneling, $t_c$.
    }
    \label{fig:leakage_wo_esd}
\end{figure}

The QPC couples to the DQD through the projector $\dyad{S(0,2)}$ in Eq.~\eqref{eq:Hint_charge_spin}.
At vanishing residual tunneling, $t_c=0$, $\ket{S(0,2)}$ remains decoupled from the $(1,1)$ manifold, hence the charge-sensing interaction $\hat{H}_\mathrm{int}^{(0)}$ alone cannot induce transitions out of this state.
For nonzero residual tunneling, spin and charge hybridize in the inhomogeneous magnetic field, and every eigenstate in the basis $\widetilde{\mathfrak B}$ of Eq.~\eqref{eq:spin_eigenbasis_t} acquires a small admixture of $\ket{S(0,2)}$.
Hence the interaction Hamiltonian $\hat H_{\rm int}^{(0)}$ in Eq.~\eqref{eq:Hint_charge_spin} is no longer diagonal in $\widetilde{\mathfrak B}$: its off-diagonal elements, proportional to $\delta\gamma\braket{i}{S(0,2)}\braket{S(0,2)}{j}$, connect every pair of eigenstates $\ket{i}$ and $\ket{j}$ that share this admixture.
This enables relaxation and leakage from both computational states, $\ket{\widetilde S(0,2)}$ and $\ket{\ddt}$.
Although the transition probabilities during each interval $\Delta\tau$ are small, their accumulation over repeated indirect measurements can produce appreciable readout errors.

Data points (gray dots) in Fig.~\ref{fig:leakage_wo_esd}(a) and (b) show the numerically computed leakage from $\ket{\widetilde S(0,2)}$ and $\ket{\ddt}$, respectively, assuming the interaction Hamiltonian $\hat{H}_{\rm int}^{(0)}$ in Eq.~\eqref{eq:Hint_charge_spin}.
In both cases, leakage increases with the integration time and becomes stronger as the residual tunneling $t_c$ increases.
Leakage from $\ket{\widetilde S(0,2)}$ is considerably larger than leakage from $\ket{\ddt}$.

We provide a detailed interpretation of the leakage results in Fig.~\ref{fig:leakage_wo_esd}(a) and (b) later in Sec.~\ref{subsec:rate_equation_leakage}, by defining transition probabilities between the energy eigenstates and analyzing the sensor-induced dynamics with a rate equation.
Here, we anticipate some of the insights to be gained there, referring to the diagram of levels and transitions in Fig.~\ref{fig:leakage_wo_esd}(c).
The comparatively fast leakage from $\ket{\widetilde S(0,2)}$ is explained by the observation that sensor backaction couples this state strongly to $\ket{\udt}$ and $\ket{\dut}$ through transitions that do not require a spin flip and hence remain active even if the local magnetic fields in the DQD are aligned.
On the other hand, leakage from $\ket{\ddt}$ proceeds through two weak pathways.
In the direct pathway, $\nu_{23}$ and $\nu_{24}$ transfer population from $\ket{\ddt}$ to $\ket{\udt}$ and $\ket{\dut}$ in a single step, mediated by the small $\ket{S(0,2)}$ admixture shared by the initial and final states.
Since both states acquire this admixture only through residual tunneling, these transition probabilities scale as $t_c^4$ and are strongly suppressed.
In the two-step pathway, $\ket{\ddt}$ first relaxes to $\ket{\widetilde S(0,2)}$ via $\nu_{12}$, a process that is slow as it requires the change of both the charge and the spin, and subsequently leaks via $\nu_{13}$ and $\nu_{14}$.
Both pathways are enabled by the misalignment of the local fields.
The direct pathway produces leakage growing linearly in time and dominates at short integration times, whereas the two-step pathway grows quadratically and takes over at longer integration times.
These weak pathways account for the much smaller leakage from $\ket{\ddt}$.

The same transitions also affect charge discrimination, because they transfer population between states with different charge character during the measurement.
Their effect on the readout infidelity is illustrated in Fig.~\ref{fig:leakage_wo_esd}(d).
At short integration times, accumulating the QPC signal reduces the overlap between the current distributions associated with the two initial states.
For finite residual tunneling, this reduction in overlap competes with measurement-induced relaxation and leakage, producing a minimum followed by an increase in infidelity.
At vanishing residual tunneling, $t_c=0$, the charge-sensing interaction does not transfer population between eigenstates of $\hat{H}_{\rm spin}$, and the infidelity continues to decrease over the plotted interval.
Suppressing residual tunneling therefore reduces both charge-readout errors and tunneling-assisted leakage.
The transition channels in Fig.~\ref{fig:leakage_wo_esd}(c) and the agreement between the QMQ results and the rate-equation curves are discussed in Sec.~\ref{subsec:rate_equation_leakage}.

\subsubsection{Electrostatic-displacement-induced leakage}
\label{subsec:ESD_leakage}

We now identify a leakage mechanism that survives even when the residual interdot tunneling is switched off.
This mechanism is caused by electrostatic displacement of the DQD orbitals due to the Coulomb interaction with the QPC charge, as depicted in Fig.~\ref{fig:spinqubit_dqd}(b).
When an electron passes through the QPC, the electrostatic potential landscape of the DQD is modified.
As a result, the equilibrium positions of the left and right dot orbitals shift by $\delta\mathbf r_L$ and $\delta\mathbf r_R$, respectively, as quantified in Appendix~\ref{app:electrostatics}.
Without a magnetic field gradient or spin-orbit coupling, such a displacement would not induce spin leakage.
In a device with a micromagnet, however, the magnetic field varies spatially.
Therefore, the orbital displacements generate effective magnetic-field shifts,
\begin{align}
    \delta\mathbf B_q
    =
    \left.
    (\delta\mathbf r_q\cdot\nabla)\mathbf B(\mathbf r)
    \right|_{\mathbf r=\mathbf r_q},
    \qquad
    q=L,R,
    \label{eq:deltaB_ESD}
\end{align}
as quantified in Appendix~\ref{app:esd-magnetic-conversion}.
This change in local magnetic fields enters the interaction Hamiltonian $\hat{H}_{\rm int}^\delta$ in Eq.~\eqref{eq:ham_esd}.
The transverse magnetic perturbations can induce spin transitions even at vanishing residual tunneling, $t_c=0$.

\begin{figure}[t]
\centering
\includegraphics[width=\linewidth]{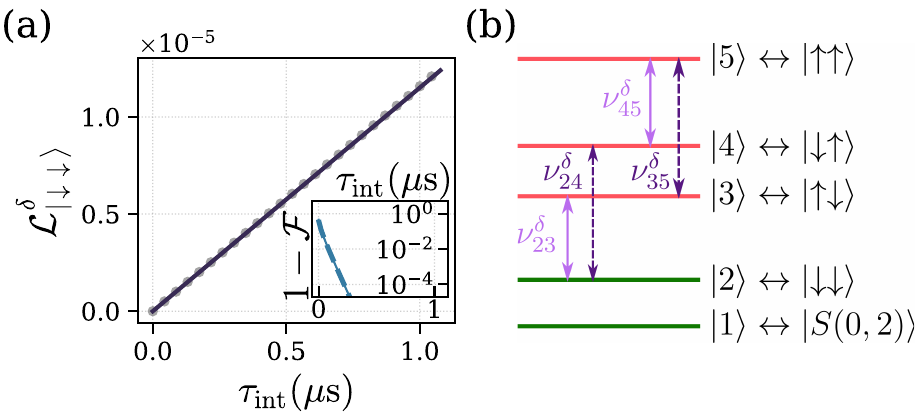}
\caption{
    Electrostatic-displacement-induced leakage from the computational subspace, at zero residual interdot tunneling, $t_c=0$.
    (a) Leakage from the initial state $\ket{\dd}$ versus integration time.
    Grey dots show numerical  results, and the solid curve shows the rate-equation prediction of Eq.~\eqref{eq:esd_leakage_short_time}.
    The inset shows the readout infidelity with electrostatic displacement (dashed curve) and without electrostatic displacement (solid curve).
    (b) QPC-induced single-spin-flip transitions within the $(1,1)$ charge sector.
    The transitions $\nu_{23}^\delta$ and $\nu_{24}^\delta$ directly connect $\ket{\dd}$ to the leakage subspace, while $\nu_{35}^\delta$ and $\nu_{45}^\delta$ connect the intermediate spin states to $\ket{\uu}$.
    Green and red levels denote the computational and leakage subspaces, respectively.
    The state $\ket{S(0,2)}$ remains is not subject to leakage.
    }
\label{fig:leakage_esd}
\end{figure}

Figure~\ref{fig:leakage_esd}(a) shows that electrostatic-displacement-induced leakage from $\ket{\dd}$ accumulates during readout even when residual tunneling is absent.
Again, we refer to Sec.~\ref{subsec:rate_equation_leakage} for a detailed interpretation and analytical results based on a rate equation.
Here we note that the electrostatic-displacement-induced leakage shown in Fig.~\ref{fig:leakage_esd}(a) is caused by local spin flip transitions, which are depicted in Fig.~\ref{fig:leakage_esd}(b).
A single local spin flip transfers population directly out of $\ket{\dd}$, while a second spin flip can transfer population to $\ket{\uu}$.

Despite this leakage, the readout infidelity is almost unaffected by electrostatic displacement, as shown in the inset of Fig.~\ref{fig:leakage_esd}(a).
For zero residual tunneling, $t_c=0$, all three accessible leakage states retain the same $(1,1)$ charge configuration as the initial blocked state, while $\ket{S(0,2)}$ remains decoupled.
The spin transitions therefore cause leakage without changing the charge configuration sensed by the QPC.
This differs from the residual-tunneling-assisted processes in Sec.~\ref{subsec:rotated_basis}, which also change the charge character sampled during readout.

The minute change in the infidelity due to electrostatic displacement can be understood from the components of $\delta\mathbf B_L$ and $\delta\mathbf B_R$ parallel to their respective local fields.
We denote their signed projections by $\delta B_q^\parallel=\delta\mathbf B_q\cdot\mathbf B_q/|\mathbf B_q|$ for $q=L,R$.
Neglecting the perpendicular magnetic-field modulations and restricting ourselves to the computational subspace, the difference between the diagonal DQD couplings for $\ket{S(0,2)}$ and $\ket{\dd}$ becomes $-\delta\gamma+ \kappa g\muB(\delta B_L^\parallel+\delta B_R^\parallel)/2$.
The parallel magnetic-field modulations thus slightly change the interaction contrast and the measurement rate.

\subsubsection{Rate-equation description of leakage}
\label{subsec:rate_equation_leakage}

\paragraph*{Tunneling-induced leakage.}
It has been shown in Ref.~\onlinecite{svastits_2026_ReadoutSweetSpots} that tunneling-assisted transitions can be described by a rate equation for the eigenstate populations of the spin-qubit Hamiltonian.
We extend this description to our spin-qubit Hamiltonian $\hat{H}_{\rm spin}$ in Eq.~\eqref{eq:Hspin_parts}, which includes the inhomogeneous micromagnetic field.
For $t_c\ll\epsilon - U$ and weak off-diagonal coupling in the basis $\widetilde{\mathfrak B}$ of Eq.~\eqref{eq:spin_eigenbasis_t}, we use first-order time-dependent perturbation theory to calculate the transition probability during a single measurement time step of length $\Delta\tau$ between two eigenstates $\ket{i},\ket{j}\in\widetilde{\mathfrak B}$.
The result reads
\begin{align}
    \nu_{ij}
    =
    \frac{4\left|V_{ij}\right|^2}{(E_i-E_j)^2}
    \sin^2\!\left[
    \frac{(E_i-E_j)\Delta\tau}{2\hbar}
    \right],
    \label{eq:gij_generic}
\end{align}
where
\begin{align}
    V_{ij}
    =
    \mel{i}{\hat{H}_{\rm int,~DQD}^{(0)}}{j}
    =
    -\delta\gamma\braket{i}{S(0,2)}\braket{S(0,2)}{j}.
    \label{eq:Vij_tunneling}
\end{align}
Here, $E_i$ is the eigenenergy of $\ket{i}$, and $\hat{H}_{\rm int,\,DQD}^{(0)}=-\delta\gamma\dyad{S(0,2)}$ denotes the DQD part of the interaction Hamiltonian in Eq.~\eqref{eq:Hint_charge_spin}.
Equation~\eqref{eq:Vij_tunneling} shows that two eigenstates are coupled whenever both carry a nonzero $\ket{S(0,2)}$ admixture.
For a discussion on the range of validity of Eq.~\eqref{eq:gij_generic}, see section S4 in Ref.~\cite{svastits_2026_ReadoutSweetSpots}.

Now, we evaluate the rates of Eq.~\eqref{eq:gij_generic} by approximating the energy eigenstates $\ket{i}$ ($i \in \{1,\dots, 5\}$) using standard (non-degenerate, time-independent) perturbation theory in the interdot tunneling energy $t_c$.
From the unperturbed energies of the $(1,1)$-states, we define the symmetric and antisymmetric combinations of the Zeeman energies,
\begin{align}
    E_s=& \tfrac12 g\muB(B_L+B_R) \nonumber \\  
    E_a=& \tfrac12 g\muB(B_L-B_R).
\end{align}
Furthermore, defining
\begin{subequations}
    \begin{align}
        \label{eq:K1}
        K_1(E_i, E_j) =& \frac{4\,t_c^2\delta\gamma^2}{\Delta E_{ij}^4}\sin^2\!\frac{\Delta E_{ij} \,\Delta\tau}{2\hbar} \\
        K_2(E_{i}, E_{k}, E_{j}) =& \frac{4\,t_c^4\delta\gamma^2}{\Delta E_{ik}^2 \,\Delta E_{kj}^2 \,\Delta E_{ij}^2}\sin^2\!\frac{\Delta E_{ij} \,\Delta\tau}{2\hbar},
    \end{align}
\end{subequations}
where $\Delta E_{ij} = E_i - E_j$ denotes the unperturbed energy difference between states $\ket{i}$ and $\ket{j}$, i.e., the energy differences at $t_c=0$.

With this notation, the transition probabilities of Eq.~\eqref{eq:gij_generic}, to leading order in $t_c$, are expressed as follows:
\begin{subequations}
    \label{eq:nu_explicit}
    \begin{align}
    \nu_{12}&= \frac{1}{2} (1-\cos{\theta_{LR}}) \;K_1\!\left(U -\epsilon, -E_s\right),\\[2pt]
    \nu_{13}&= \frac{1}{2} (1+\cos{\theta_{LR}}) \;K_1\!\left(U -\epsilon, E_a\right),\\[2pt]
    \nu_{14}&= \frac{1}{2} (1+\cos{\theta_{LR}}) \;K_1\!\left(U - \epsilon,-E_a\right),\\[2pt]
    \nu_{15}&= \frac{1}{2} (1-\cos{\theta_{LR}}) \;K_1\!\left(U-\epsilon, E_s\right),\\*[2pt]
    \nu_{23}&= \frac{1}{4} \sin^2{\theta_{LR}} \;K_2\!\left(-E_s, U-\epsilon, E_a\right),\\[2pt]
    \nu_{24}&= \frac{1}{4} \sin^2{\theta_{LR}} \;K_2\!\left(-E_s, U-\epsilon, -E_a\right),\\[2pt]
    \nu_{25}&= \sin^4 \frac{\theta_{LR}}{2} \;K_2\!\left(-E_s, U-\epsilon, E_s\right),\\[2pt]
    \nu_{34}&= \cos^4\frac{\theta_{LR}}{2} \;K_2\!\left(E_a, U-\epsilon, -E_a\right),\\[2pt]
    \nu_{35}&= \frac{1}{4} \sin^2{\theta_{LR}} \;K_2\!\left(E_a, U-\epsilon, E_s\right),\\[2pt]
    \nu_{45}&= \frac{1}{4} \sin^2{\theta_{LR}} \;K_2\!\left(-E_a, U-\epsilon, E_s\right).
    \end{align}
\end{subequations}
The state indices in the subscript are ordered from lower to higher energy in the basis $\mathfrak{\widetilde{B}}$ in Eq.~\eqref{eq:spin_eigenbasis_t}.
Transitions to $S(2,0)$ are ignored as it is a higher-energy state.

The transition probabilities $\nu_{1j}$ in Eq.~\eqref{eq:nu_explicit} scale as $t_c^2$, because state $\ket{1} \approx \ket{S(0,2)}$, and the other state $\ket{j}$ carries a tunneling-induced, linear-in-$t_c$ admixture with $\ket{S(0,2)}$.
The transition probabilities $\nu_{ij}$ for $i,j \neq 1$ scale as $t_c^4$, because both the initial and the final state acquire a linear-in-$t_c$ admixture with $\ket{S(0,2)}$ through residual tunneling.
Furthermore, for parallel local fields, $\theta_{LR}=0$, only $\nu_{13}$, $\nu_{14}$ and $\nu_{34}$ remain finite; out of these,  $\nu_{13}$, $\nu_{14}$ contribute to leakage directly.
The angle dependence of the transition probabilities $\nu_{ij}$ is shown in Fig.~\ref{fig:g1j-angle}.
Equations~\eqref{eq:nu_explicit} neglect the exchange coupling of $\ket{\udt}$ and $\ket{\dut}$.
When this coupling is comparable to $|E_a|$, it redistributes $\nu_{13}$ and $\nu_{14}$ between the two states, while their sum, which controls the leakage, remains nearly unchanged.

The transition mechanisms discussed above can be described by the same $5\times 5$ rate equation.
The system is initialized in one of the two computational states, $\ket{\widetilde S(0,2)}$ or $\ket{\ddt}$.
The state can leak to three other states, so the relevant populations are
\begin{subequations}
\begin{align}
    P_1 &\equiv \Tr\sbr{\ketbra{\widetilde S(0, 2)}{\widetilde S(0, 2)}\mathcal{M}\sbr{\hat{\rho}_{\rm pre}}},\\
    P_2 &\equiv \Tr\sbr{\ketbra{\ddt}{\ddt}\mathcal{M}\sbr{\hat{\rho}_{\rm pre}}},\\
    P_3 &\equiv \Tr\sbr{\ketbra{\udt}{\udt}\mathcal{M}\sbr{\hat{\rho}_{\rm pre}}},\\
    P_4 &\equiv \Tr\sbr{\ketbra{\dut}{\dut}\mathcal{M}\sbr{\hat{\rho}_{\rm pre}}},\\
    P_5 &\equiv \Tr\sbr{\ketbra{\uut}{\uut}\mathcal{M}\sbr{\hat{\rho}_{\rm pre}}}.
\end{align}
\end{subequations}
Recall that $\mathcal{M}\sbr{\hat{\rho}_{\rm pre}}$ is the DQD state at a given integration time.
The corresponding coarse-grained rate equation is
\begin{align}
    \frac{dP_i}{d\tau}
    =\frac{1}{\Delta\tau}
    \sum_{j\neq i}
    \nu_{ij}
    \left( P_j - P_i \right),
    \quad i,j=1,\ldots,5.
    \label{eq:rate_equations_spin}
\end{align}
Here we used the symmetry of the transition probabilities, $\nu_{ij}=\nu_{ji}$.
Since $\nu_{ij}$ is the transition probability per QMQ step, $\nu_{ij}/\Delta\tau$ is the corresponding rate.
In matrix form,
\begin{align}
    \frac{d\mathbf P}{d\tau}
    =
    \frac{1}{\Delta\tau}\mathfrak{M}\mathbf P ,
    \label{eq:rate_eqn_general}
\end{align}
with
\begingroup
\setlength{\arraycolsep}{2.5pt}
\begin{align}
    \mathfrak{M}=
    \begin{pmatrix}
    -\Sigma_1 & \nu_{12} & \nu_{13} & \nu_{14} & 0\\
    \nu_{12} & -\Sigma_2 & \nu_{23} & \nu_{24} & 0\\
    \nu_{13} & \nu_{23} & -\Sigma_3 & 0 & 0\\
    \nu_{14} & \nu_{24} & 0 & -\Sigma_4 & 0\\
    0 & 0 & 0 & 0 & 0
    \end{pmatrix},
    \label{eq:rate_matrix_general}
\end{align}
\endgroup
where $\Sigma_i=\sum_{j\neq i}\nu_{ij}$ ensures conservation of the total population.
For residual tunneling, the relevant transition probabilities are those of Eq.~\eqref{eq:nu_explicit}.
The transition probabilities $\nu_{15}$ is omitted being weak compared to $\nu_{13, 14}$:  $\nu_{15}/\nu_{13}\sim 10^{-6}$.
The transition probabilities $\nu_{35}$ and $\nu_{45}$ connect leakage states only and are negligible compared with $\nu_{13}$ and $\nu_{14}$ ($\nu_{35,45}/\nu_{13,14} \sim 10^{-5}$), which return population from $\ket{\udt}$ and $\ket{\dut}$ to $\ket{\widetilde S(0,2)}$.
The transition probabilities $\nu_{25}$ and $\nu_{34}$ are omitted from Eq.~\eqref{eq:rate_matrix_general}, since the former requires two spin flips and the latter only redistributes population within the leakage subspace.

The leakage from $ \ket{\widetilde S(0,2)} $ and $ \ket{\ddt} $ is then
\begin{align}
    \mathcal L(\tau)
    =
    P_3(\tau)+P_4(\tau), 
    \label{eq:leakage_from_S}
\end{align}
where
\begin{align}
    \mathbf P(\tau)
    =
    \exp(\mathfrak{M}\tau /\Delta\tau)\mathbf{P}(0),
    \label{eq:rate_solution}
\end{align}
for initial states $\mathbf{P}(0) = (1,0,0,0,0)^T$ and $\mathbf{P}(0)=(0,1,0,0,0)^T$, respectively.

In the parameter regime relevant to the micromagnet device considered here \cite{Unseld2025,unseld2025Zenodo}, the numerically extracted transition probabilities satisfy the approximate hierarchy (see Appendix~\ref{app:micromagnet-rates})
\begin{align}
    \nu_{23}\approx\nu_{24}\ll\nu_{12}\ll\nu_{13}\approx\nu_{14}.
    \label{eq:rate_hierarchy}
\end{align}
Replacing the pairs $(\nu_{13},\nu_{14})$ and $(\nu_{23},\nu_{24})$ with their means, $\bar\nu_{13}\equiv(\nu_{13}+\nu_{14})/2$ and $\bar\nu_{23}\equiv(\nu_{23}+\nu_{24})/2$, Eq.~\eqref{eq:rate_solution} gives
\begin{align}
    \mathcal L_{\ket{\widetilde S(0,2)}}(\tau)
    ={}&
    \frac{1}{2} - \frac{1}{4}(A_{+} + A_{-})
    \nonumber\\
    &+
    \frac{2\nu_{12} - 5\bar\nu_{13} + 3\bar\nu_{23}}{4\nu_0}(A_{+} - A_{-}),
    \label{eq:leakage_from_S_explicit}
\end{align}
where $A_{\pm}=\exp[-(p_0\pm \nu_0)\tau/(2\Delta\tau)]$, $p_0=2\nu_{12}+3\bar\nu_{13}+3\bar\nu_{23}$, and $\nu_0^2=p_0^2-16\left(\nu_{12}\bar\nu_{13}+\nu_{12}\bar\nu_{23}+2\bar\nu_{13}\bar\nu_{23}\right)$.
Leakage from $\ket{\ddt}$ proceeds both directly through $\nu_{23}$ and $\nu_{24}$ and indirectly through relaxation to $\ket{\widetilde S(0,2)}$ followed by transfer to $\ket{\udt}$ or $\ket{\dut}$, giving
\begin{align}
    \mathcal L_{\ket{\ddt}}(\tau)
    ={}&
    \frac{1}{2} - \frac{1}{4}(A_{+} + A_{-})
    \nonumber\\
    &+
    \frac{2\nu_{12} + 3\bar\nu_{13} - 5\bar\nu_{23}}{4\nu_0}(A_{+} - A_{-}).
    \label{eq:leakage_from_dd_explicit}
\end{align}
For $\bar\nu_{23}=0$, the prefactor in Eq.~\eqref{eq:leakage_from_dd_explicit} reduces to $p_0/(4\nu_0)$, describing the purely two-step pathway.

The close agreement between the full QMQ simulations and the rate-equation results in Fig.~\ref{fig:leakage_wo_esd}(a) and (b) confirms that these dominant transition pathways capture the leakage dynamics.
At times short compared with the population-transfer times, Eqs.~\eqref{eq:leakage_from_S_explicit} and \eqref{eq:leakage_from_dd_explicit} give
\begin{subequations}
    \label{eq:leakage_short_time}
    \begin{align}
    \label{eq:tunnelingSleakage}
    \mathcal L_{\ket{\widetilde S(0,2)}}(\tau)
    &\sim (\nu_{13}+\nu_{14})\frac{\tau}{\Delta\tau},\\\label{eq:tunnelingdowndownleakage}
    \mathcal L_{\ket{\ddt}}(\tau)
    &\sim 
    (\nu_{23}+\nu_{24}) \frac{\tau}{\Delta\tau}
    +\frac{1}{2}\nu_{12}(\nu_{13}+\nu_{14})\left(\frac{\tau}{\Delta\tau}\right)^2.
    \end{align}
\end{subequations}
The linear terms reflect the direct leakage from the initial state, and the quadratic term reflects the two-step pathway from $\ket{\ddt}$ via $\ket{\widetilde S(0,2)}$.
For the blocked state, the two contributions become equal at
\begin{equation}
    \frac{\tau^\ast}{\Delta\tau}
    =
    \frac{2(\nu_{23}+\nu_{24})}{\nu_{12}(\nu_{13}+\nu_{14})}.
    \label{eq:crossover_time}
\end{equation}
Since both $\nu_{23}+\nu_{24}$ and $\nu_{12}(\nu_{13}+\nu_{14})$ scale as $t_c^4$, the crossover time is independent of the residual tunneling and is set by the field configuration.
For the parameters of Appendix~\ref{app:micromagnet-rates}, $\tau^\ast\approx4.4\times10^{3}\,\Delta\tau\approx0.48~\mu\mathrm{s}$.
Leakage from $\ket{\ddt}$ is thus dominated by the direct channels for $\tau\lesssim\tau^\ast$ and by the two-step pathway for $\tau\gtrsim\tau^\ast$.

For nonzero $\nu_{12}$ and $\bar\nu_{13}$, the slower exponential is $A_-=\exp[-(p_0-\nu_0)\tau/(2\Delta\tau)]$.
At long integration times, Eqs.~\eqref{eq:leakage_from_S_explicit} and \eqref{eq:leakage_from_dd_explicit} give
\begin{subequations}
    \begin{align}
        \mathcal L_{\ket{\widetilde S(0,2)}}(\tau)
        &= \frac12 + \frac{5\bar\nu_{13}-2\nu_{12}-3\bar\nu_{23}-\nu_0}{4\nu_0}\,A_- + \mathcal O(A_+),\\
        \mathcal L_{\ket{\ddt}}(\tau)
        &= \frac12 - \frac{2\nu_{12}+3\bar\nu_{13}-5\bar\nu_{23}+\nu_0}{4\nu_0}\,A_- + \mathcal O(A_+).
    \end{align}
\end{subequations}
The limiting leakage of $1/2$ reflects equal populations of the four connected states when the weak transition $\nu_{15}$ is neglected.
The blocked-state leakage approaches this value from below, while the singlet leakage approaches it from above if $\nu_{12}<\bar\nu_{13}$.
Since $\bar\nu_{23}\ll\nu_{12},\bar\nu_{13}$, the direct transitions barely affect the long-time dynamics, and their role is confined to integration times $\tau\lesssim\tau^\ast$.

\paragraph*{Electrostatic-displacement-induced leakage.}
At $t_c=0$, the tunneling-assisted channels vanish and the singlet readout branch remains decoupled, so $\mathcal L_{\ket{S(0,2)}}^\delta(\tau)=0$ at all integration times.
In this limit it holds that $\widetilde{\mathfrak B}=\mathfrak B$, with the spin states defined in Eq.~\eqref{eq:spin_eigenbasis_t0}.
The displaced orbitals sample the inhomogeneous magnetic field at a finite distance from their equilibrium positions, where the spin basis was defined.
The transition probability between two eigenstates $\ket{i}$ and $\ket{j}$ is controlled by the corresponding off-diagonal matrix element,
\begin{align}
    V_{ij}^{\delta}
    =
    \langle i|
    \hat H_{\rm int,~DQD}^{\delta}
    |j\rangle ,
\end{align}
where $\hat H_{\rm int,\,DQD}^{\delta}$ is the DQD part of the interaction Hamiltonian in Eq.~\eqref{eq:ham_esd}.
To leading order, the transition probability per QMQ step takes the same form as Eq.~\eqref{eq:gij_generic} \cite{svastits_2026_ReadoutSweetSpots},
\begin{align}
    \nu_{ij}^{\delta}
    =
    \frac{4|V_{ij}^{\delta}|^2}{(E_i-E_j)^2}
    \sin^2
    \left(
    \frac{(E_i-E_j)\Delta\tau}{2\hbar}
    \right),
    \label{eq:generic_ESD_rate}
\end{align}
where $E_i-E_j$ is the energy splitting between the two eigenstates.
If each field modulation $\delta\mathbf B_q$ is parallel to its local field $\mathbf B_q$, then $[\hat H_{\rm int}^\delta,\hat H_{\rm spin}]=0$ and, consequently, $V_{ij}^\delta=0$ for $i\ne j$.
Therefore, electrostatic-displacement-induced leakage is caused by the perpendicular components of $\delta\mathbf B_L$ and $\delta\mathbf B_R$.

The full numerical simulations use the complete QMQ measurement operations, while Eq.~\eqref{eq:generic_ESD_rate} provides the analytic interpretation of the dominant leakage channels.
At $t_c=0$, the transverse electrostatic-displacement-induced perturbations generate the four single-spin-flip channels within the $(1,1)$ manifold depicted in Fig.~\ref{fig:leakage_esd}(b),
\begin{subequations}
    \label{eq:esd_channels}
    \begin{align}
    \ket{\dd} &\longleftrightarrow \ket{\ud} &&:\ \nu_{23}^\delta, \\
    \ket{\dd} &\longleftrightarrow \ket{\du} &&:\ \nu_{24}^\delta, \\
    \ket{\ud} &\longleftrightarrow \ket{\uu} &&:\ \nu_{35}^\delta, \\
    \ket{\du} &\longleftrightarrow \ket{\uu} &&:\ \nu_{45}^\delta.
    \end{align}
\end{subequations}
The first two transitions directly transfer population out of $\ket{\dd}$, whereas the latter two allow for subsequent population transfer to $\ket{\uu}$.

Since the spins are not coupled by exchange at $t_c=0$, the matrix element and energy gap associated with flipping one spin are independent of the orientation of the other spin.
Consequently, we can write
\begin{subequations}
    \label{eq:v_LR_rates}
    \begin{align}
        \nu_{23}^\delta &=\nu_{45}^\delta\equiv\nu_L^\delta= \kappa^2 \frac{|\delta\mathbf  B_L^\perp|^2}{B_L^2}\,\sin^2\!\frac{g\muB B_L\Delta\tau}{2\hbar},\\
        \nu_{24}^\delta &=\nu_{35}^\delta\equiv\nu_R^\delta= \kappa^2\frac{|\delta\mathbf B_R^\perp|^2}{B_R^2}\,\sin^2\!\frac{g\muB B_R\Delta\tau}{2\hbar}
    \end{align}
\end{subequations}
where $\nu_L^\delta$ and $\nu_R^\delta$ are the left- and right-dot spin transition probabilities per QMQ indirect measurement interval, respectively.

At $t_c=0$, we use the eigenbasis, $\mathfrak{B}$ in Eq.~\eqref{eq:spin_eigenbasis_t0} and retain the five populations in the same order as in Eq.~\eqref{eq:rate_matrix_general}.
The populations obey the rate Eq.~\eqref{eq:rate_eqn_general}, with the tunneling-induced matrix of Eq.~\eqref{eq:rate_matrix_general} replaced by the electrostatic displacement-induced matrix $\mathfrak{M}^{\delta}$ determined by the single-spin-flip probabilities in Eq.~\eqref{eq:v_LR_rates}.
Defining $\Sigma^\delta=\nu_L^\delta+\nu_R^\delta$, we obtain
\begin{equation}
    \mathfrak{M}^{\delta} =
    \begin{pmatrix}
        0 & 0             & 0             & 0             & 0             \\
        0 & -\Sigma^\delta & \nu_L^\delta & \nu_R^\delta & 0             \\
        0 & \nu_L^\delta & -\Sigma^\delta & 0             & \nu_R^\delta \\
        0 & \nu_R^\delta & 0             & -\Sigma^\delta & \nu_L^\delta \\
        0 & 0             & \nu_R^\delta & \nu_L^\delta & -\Sigma^\delta
    \end{pmatrix}.
    \label{eq:rate_matrix_esd}
\end{equation}
The zero first row and column reflect the decoupling of $\ket{S(0,2)}$, while each of the four $(1,1)$ states is connected to two others by a left- or right-spin flip.
For the initial state $\ket{\dd}$, Eq.~\eqref{eq:rate_solution} with $\mathfrak{M} \rightarrow \mathfrak{M}^{\delta}$ gives the leakage
\begin{align}
    \mathcal L_{\ket{\dd}}^{\delta}(\tau) &=1-P_2(\tau) \nonumber\\
    &=1-\frac14
    \left(1+e^{-2\nu_L^\delta \tau/\Delta\tau}\right)
    \left(1+e^{-2\nu_R^\delta \tau/\Delta\tau}\right).
\label{eq:leakage_dd_esd}
\end{align}
At short integration times it reduces to 
\begin{equation}
    \label{eq:esd_leakage_short_time}
    \mathcal L_{\ket{\dd}}^{\delta}(\tau)\approx(\nu_L^\delta+\nu_R^\delta)\tau/\Delta\tau.
\end{equation}
The linear growth in time reflects the direct leakage pathway from the initial state.
The above analytical result agrees with the QMQ simulation in Fig.~\ref{fig:leakage_esd}(a).

For nonzero $\nu_L^\delta$ and $\nu_R^\delta$, the four $(1,1)$ spin states become equally populated, and Eq.~\eqref{eq:leakage_dd_esd} gives the long-time approach to the limiting leakage of $3/4$,
\begin{align}
\mathcal L_{\ket{\dd}}^\delta(\tau)
&\approx \frac34 -\frac14\left(e^{-2\nu_L^\delta \tau/\Delta\tau}+e^{-2\nu_R^\delta \tau/\Delta\tau}\right).
\end{align}
The slower spin flip therefore sets the decay time $\Delta\tau/[2\min(\nu_L^\delta, \nu_R^\delta)]$.
For unequal spin-flip probabilities, the leading exponential has weight $1/4$, while for $\nu_L^\delta =\nu_R^\delta$ the two contributions add to give a weight of $1/2$.

\begin{table*}[t]
    \centering
    \caption{Dominant QPC-induced transitions, leakage, and back-action contributions to readout infidelity for different values of the residual interdot tunnel coupling $t_c$ and local-field misalignment angle $\theta_{LR}$.
    The listed $\nu_{ij}$ and $\nu_{ij}^{\delta}$ are the transition probabilities per QMQ measurement step due to residual tunneling [Eq.~\eqref{eq:nu_explicit}] and electrostatic displacement [Eq.~\eqref{eq:v_LR_rates}], respectively.
    For the aligned fields in the first two rows ($\theta_{LR}=0^\circ$), the cited panels of Fig.~\ref{fig:leakage_wo_esd} illustrate qualitatively similar leakage and infidelity trends at finite misalignment.
    The final row includes both residual tunneling and electrostatic displacement at finite misalignment.
    Figures~\ref{fig:leakage_wo_esd} and~\ref{fig:leakage_esd} show the two mechanisms separately and suggest that residual tunneling gives the dominant contribution to readout back-action for the parameters considered.}
    \setlength{\tabcolsep}{5pt}
    \begin{tabular}{c c c c c}
    \hline\hline
    Parameters & Active  & Leakage & Readout  & References \\
     & transitions &  & infidelity &  \\
    \hline
    $(t_c = 0, \, \theta_{LR} = 0^\circ)$ & \xmark & \xmark & \xmark & Ref.~\cite{svastits_2026_ReadoutSweetSpots}, Fig.~\ref{fig:leakage_wo_esd}(d) \\
    
    $(t_c > 0, \, \theta_{LR} = 0^\circ)$ & $\nu_{13},\,\nu_{14}$ & $\mathcal L_{\ket{\widetilde{S}(0,2)}}$ & \cmark & Ref.~\cite{svastits_2026_ReadoutSweetSpots}, Fig.~\ref{fig:leakage_wo_esd}(a), (d) \\

    $(t_c = 0, \, \theta_{LR} > 0^\circ)$ & $\nu^\delta_{23},\,\nu^\delta_{24},\,\nu^\delta_{35},\,\nu^\delta_{45}$ & $\mathcal L_{\ket{{\dd}}}^\delta$ & \xmark & Fig.~\ref{fig:leakage_esd}(a) \\
    
    $(t_c > 0, \, \theta_{LR} > 0^\circ)$ & $\nu_{12},\,\nu_{13},\,\nu_{14},\,\nu_{23},\,\nu_{24},\, \nu^\delta_{23},\,\nu^\delta_{24},\,\nu^\delta_{35},\,\nu^\delta_{45}$ & $\mathcal L_{\ket{\widetilde{S}(0,2)}}$, $\mathcal L_{\ket{\widetilde{\dd}}}$, $\mathcal L_{\ket{\widetilde{\dd}}}^\delta$ & \cmark & Figs.~\ref{fig:leakage_wo_esd}(a), (b), (d), \ref{fig:leakage_esd}(a)\\
    \hline\hline
    \end{tabular}
    \label{tab:leakage_summary}
\end{table*}

\subsubsection{Summary of leakage mechanisms}
%
Table~\ref{tab:leakage_summary} summarizes the transitions activated by residual interdot tunneling, local-field
misalignment, and electrostatic displacement.
Finite residual tunneling hybridizes the doubly occupied singlets with
the $(1,1)$ spin states, enabling charge-sensor back-action
to induce relaxation and leakage.
In Ref.~\onlinecite{svastits_2026_ReadoutSweetSpots} this effect was studied in the special case when $\mathbf{B}_L \parallel \mathbf{B}_R$, i.e. $\theta_{LR} = 0$. 
In that case, only the transitions $\ket{\widetilde{S}(0, 2)} \leftrightarrow \ket{\udt}$ and $\ket{\widetilde{S}(0, 2)} \leftrightarrow \ket{\dut}$ are activated, i.e., only those have nonzero transition probabilities. 
With $\theta_{LR} > 0$, new transitions are activated, as shown by Fig.~\ref{fig:leakage_wo_esd}(c).
Even with completely switched-off residual tunneling, $t_c=0$, electrostatic displacement can independently activate the leakage
transitions $\nu_{23}^\delta$ and $\nu_{24}^\delta$ when the orbital displacement
produces a magnetic perturbation transverse to the local
quantization axes. These transitions preserve the $(1,1)$
charge configuration and can therefore disturb the spin state
without producing an incorrect {inference}.

The electrostatic origin of electrostatic displacement also makes its magnitude sensitive to the surrounding metallic gates.
Within the grounded-plane approximation of Appendix~\ref{app:esd-electrostatics}, reducing the separation between the electron plane and the metallic screening plane reduces the QPC-induced orbital displacements.
However, stronger screening may also weaken the electrostatic coupling that makes the QPC sensitive to the DQD charge state.
A reduction in this charge-dependent response could lower the measurement rate and increase the integration time required for reliable discrimination, partly offsetting the benefit of reduced electrostatic-displacement-induced transition probabilities.
Optimizing the gate height therefore requires balancing the reduction in electrostatic-displacement-induced leakage against the accompanying change in QPC charge sensitivity. 
A quantitative assessment of this trade-off lies beyond the scope of the present work.

Metallic screening should consequently be assessed through its effects on both electrostatic-displacement-induced leakage and charge sensitivity.
More generally, readout conditions should provide sufficient integration time for reliable charge discrimination while limiting the population transferred outside the intended readout subspace.
We next consider how instrumental noise and quasistatic QPC charge noise affect this balance.

\subsection{Readout errors in spin-qubit readout}
\label{sec:spinq_charge_sensor_noise}

We now combine the measurement-induced back-action discussed above with the {instrumental noise} and quasistatic QPC charge noise introduced in Secs.~\ref{sec:amp_noise} and \ref{sec:charge_noise_model}.
The same noise prescriptions apply to spin-qubit readout: {instrumental} noise adds uncertainty to the transmission record, whereas quasistatic charge noise shifts the {QPC's transmission probability} between successive shots.
Figure~\ref{fig:SpinQ_readout_Noisy} illustrates their effects on the readout infidelity.
We distinguish changes in charge discrimination from changes in the underlying leakage dynamics.

\subsubsection{Effect of the instrumental noise}
\label{subsec:spin-amp-noise}
Following Sec.~\ref{sec:amp_noise}, we describe instrumental noise by the dimensionless quantity $\sigma_{ad}$, which represents the standard deviation of the added QPC-referred current noise expressed in electron-count units for a single indirect measurement.
Its contribution to the electron-count variance is $N\sigma_{ad}^{2}$, and the measured distribution is obtained by convolving the spin-qubit QMQ counting statistics with the corresponding Gaussian kernel $\mathcal{G}(x; \mu_r, \sigma_{\mathrm{eff}, ad}^2)$ with mean $\mu_r$ and the effective electron-count variance, $\sigma_{\mathrm{eff}, ad}^2$ {as in Eq.~\eqref{eq:amp_effective_variance}}.
This classical processing changes the assignment statistics without modifying the unconditional state evolution.
Consequently, the relaxation and leakage probabilities at a fixed integration time remain unchanged.

Figure~\ref{fig:SpinQ_readout_Noisy}(a) shows the resulting readout infidelity for residual tunneling, $t_c=0.0$ and $0.5~\mu\mathrm{eV}$.
At vanishing residual tunneling, $t_c=0$, the added noise slows the decrease of the discrimination error, as in the charge-qubit case.
Its contribution to the transmission-ratio variance scales as $\sigma_{ad}^{2}/N$, so it can be reduced by extending the integration time and does not by itself produce a nonzero asymptotic error floor.
For weak residual tunneling, $t_c$, the slower improvement in discrimination competes with tunneling-assisted relaxation and leakage.
For the parameters shown, instrumental noise raises the minimum infidelity and shifts it to a longer integration time.

When electrostatic displacement is present, additional integration time also allows more spin leakage to accumulate, although instrumental noise does not itself increase the leakage rate.
The distinction identified in Sec.~\ref{subsec:ESD_leakage} therefore remains relevant: at vanishing residual tunneling $t_c=0$, the readout fidelity can improve with increasing integration time, while electrostatic-displacement-induced leakage continues to grow.

\subsubsection{Effect of quasistatic QPC charge noise}
\label{subsec:spin-charge-noise}
We next apply the quasistatic noise model of Sec.~\ref{sec:charge_noise_model}, in which the QPC tunneling amplitude is randomized as $\gamma\rightarrow\gamma+\xi$, with $\xi$ drawn from a zero-mean Gaussian distribution of standard deviation $\sigma_c$.
The random component {$\xi$} is drawn independently for each readout shot, but held fixed for the time evolution within each shot.
The measurement interval $\Delta\tau$, the coupling $\delta\gamma$, and the electrostatic-displacement-induced magnetic perturbations are held fixed.
The noise-averaged measurement operations are obtained by averaging the complete readout operations 
with fixed $\xi$'s.

Within this model, the fluctuation changes the conditional transmission statistics. 
However, it does not change the unconditional spin evolution, since the additional meter term $\xi\,\hat I\otimes\hat\tau_x$ commutes with the remaining system--meter Hamiltonian, and its contribution disappears upon tracing out the meter.
Quasistatic QPC charge noise therefore does not independently increase either the tunneling-assisted or the electrostatic-displacement-induced leakage probabilities at a fixed integration time.

Its effect on charge discrimination differs qualitatively from that of instrumental noise.
The common offset throughout each shot produces a count variance proportional to $N^2$ {as derived in} Sec.~\ref{sec:charge_noise_model}.
The associated uncertainty in the transmission ratio therefore does not average away with increasing integration time.
Figure~\ref{fig:SpinQ_readout_Noisy}(b) shows the resulting discrimination 
floor even at vanishing residual tunneling, $t_c=0$, for finite charge noise.
For weak residual tunneling $t_c$, this broadening combines with errors from relaxation and leakage.
At the noise strength shown, the discrimination floor dominates much of the plotted interval, making the tunneling-induced minimum less pronounced.

Together, these results distinguish uncertainty in the measured charge signal from the underlying spin disturbance.
Instrumental noise slows charge discrimination, while quasistatic QPC charge noise additionally produces a floor for the readout error. 
Residual tunneling and electrostatic displacement generate the population transfers discussed in Sec.~\ref{subsec:leakage_definition}.
Their consequences must be assessed alongside the readout infidelity, since improved charge discrimination does not necessarily imply reduced leakage.

\begin{figure}[t]
    \centering
    \includegraphics[width=\linewidth]{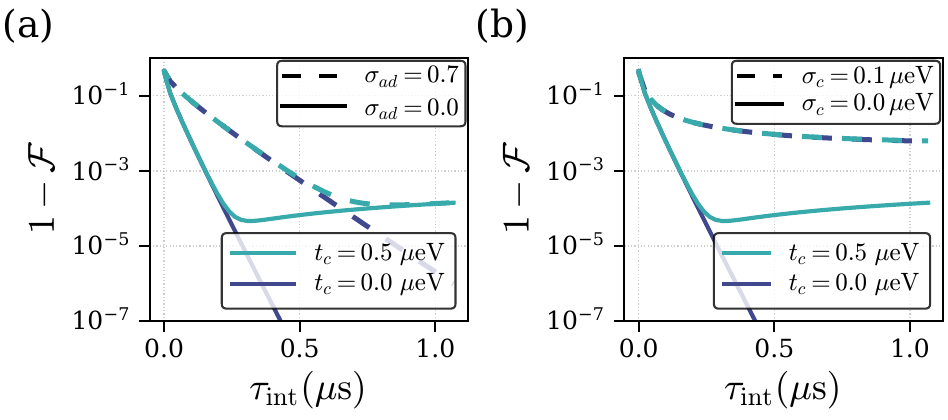}
    \caption{
    Effects of instrumental noise and quasistatic QPC charge noise on spin-qubit readout infidelity.
    (a) Readout infidelity for $t_c=0$ (blue) and $0.5~\mu\mathrm{eV}$ (teal), with $\sigma_{ad}=0$ (solid) and $0.7$ (dashed).
    (b) Corresponding results for quasistatic QPC charge noise, with $\sigma_c=0$ (solid) and $0.1~\mu\mathrm{eV}$ (dashed).
    The two noise sources are considered separately: $\sigma_c=0$ in (a), and $\sigma_{ad}=0$ in (b).
    Intrinsic QPC shot noise is included throughout.
    }
    \label{fig:SpinQ_readout_Noisy}
\end{figure}

\section{Discussion}
\label{sec:discussion}

\subsection{Hidden leakage}

An important finding of this work is that readout-induced leakage need not be accompanied by readout errors.
We refer to such processes as \emph{hidden leakage}: transitions that take the system out of the computational subspace while preserving the charge configuration sensed by the QPC.
Since the QPC current, and hence the inferred outcome, is unaffected, the measurement result is assigned correctly, yet the post-measurement state is no longer a qubit state.
The clearest example is the electrostatic-displacement mechanism of Sec.~\ref{subsec:ESD_leakage}: even at vanishing interdot tunneling, $t_c=0$, the QPC-induced displacement of the electrons in the micromagnet field gradient drives spin flips of the blocked state within the $(1,1)$ charge configuration, producing leakage while leaving the readout infidelity essentially unchanged (see Fig.~\ref{fig:leakage_esd}).
The tunneling-assisted transitions $\nu_{23}$ and $\nu_{24}$ are likewise charge-preserving and thus hidden, at least until the leaked state tunnels to $S(0,2)$.

Hidden leakage is not captured by the readout fidelity, the figure of merit most commonly used to characterize spin-qubit readout.
A high measured readout fidelity therefore does not certify that the measurement left the qubit in the computational subspace.
This distinction is unimportant for a final, destructive measurement, but it is essential for mid-circuit measurements \cite{Jones2025MCMSilicon,Hazra2025}, for measurement-based reset \cite{Geher2025ResetOrNot}, and for repeated parity measurements in quantum error correction, where the post-measurement state is used in subsequent operations and undetected leakage can propagate as correlated errors \cite{Miao2023OvercomingLeakage}.
A complete characterization of readout should therefore quantify leakage alongside the readout error.
We note that hidden leakage is hidden only from a single charge measurement; it can be revealed by a purpose-built measurement sequence, e.g., by the protocol proposed in Sec.~S8 of the Supplementary Material of Ref.~\cite{svastits_2026_ReadoutSweetSpots}.

\subsection{Leakage rates and their parameter dependence}

In Sec.~\ref{subsec:rate_equation_leakage}, we described the QPC-induced transitions using the transition probabilities $\nu_{ij}$ and $\nu_{ij}^\delta$, which are expressed analytically in Eq.~\eqref{eq:nu_explicit} and Eq.~\eqref{eq:v_LR_rates}.
These expressions describe the dependence of the transition rates on the model parameters, and hence facilitate the interpretation of experimental results, as well as the informed and optimized readout design of future spin qubit devices.
We discuss these expressions here in the simple case when the magnetic-field gradient is relatively weak, i.e., when the difference of the two local magnetic fields in the two dots is much smaller than their sum.

Consider first the case of significant residual tunneling, and disregard the displacement-induced transitions. 
In the weak-gradient case, it holds that $\theta_{LR} \ll 1$, and hence the fastest transitions are $\nu_{13}$ and $\nu_{14}$, since they are the only transitions that are second order in $t_c$ and zeroth order in $\theta_{LR}$.
In this case, leakage from $\ket{\widetilde{S}(0,2)}$ is described by the rate (see also Eq.~\eqref{eq:tunnelingSleakage})
\begin{equation}
\label{eq:gammaleak}
\Gamma_\mathrm{leak} = \frac{\nu_{13} + \nu_{14}}{\Delta \tau} \approx 
\frac{2 K_1(U-\epsilon,0)}{\Delta \tau}
\approx \frac{4 t_c^2 \delta \gamma^2}{\left(\epsilon-U\right)^4\Delta \tau}.
\end{equation}
Here, in the first approximation, we used $E_a \approx 0$, and in the second approximation, we replaced the sine-squared factor of Eq.~\eqref{eq:K1} by $1/2$ for simplicity.
With our standard parameters $\delta \gamma = 0.5\, \mu\mathrm{eV}$, $\Delta \tau = 0.11 \, \mathrm{ns}$, $\epsilon - U = 50 \, \mu\mathrm{eV}$, and $t_c = 2 \, \mu\mathrm{eV}$, we find $\Gamma_\mathrm{leak} \approx 5.8\, \mathrm{kHz}$, corresponding to a leakage time of $T_\mathrm{leak} \approx 172 \, \mu\mathrm{s}$.
This implies that the leakage probability during a measurement of time $\tau_\mathrm{int}$ can reach $\sim 1$ \% (cf.~Fig.~\ref{fig:leakage_wo_esd}), which is very significant. 

On the one hand, according to Eq.~\eqref{eq:gammaleak}, this problem can be mitigated by orders of magnitude by decreasing the residual tunneling $t_c$, or by forcing the electron in the left dot to a third dot lying on the left side of that dot.
Another way to mitigate the problem is by increasing the detuning $\epsilon$; see Sec.~\ref{sec:valleysplitting} for a discussion of the latter.
On the other hand, the leakage problem is made worse by a poor amplification chain: increasing the instrumental noise increases the optimal integration time, and hence increases the leakage probability at the end of the measurement.

Assume now that the residual tunneling can be switched off ($t_c = 0$), and consider the leakage caused by the electrostatic displacement effect. 
In this case, 
the most relevant transition probabilities are $\nu^\delta_{23} \equiv \nu^\delta_L$ and $\nu^\delta_{24} \equiv \nu^\delta_R$, inducing leakage from the computational state $\ket{\dd}$.
These probabilities are expressed in Eq.~ \eqref{eq:v_LR_rates}, and the corresponding leakage rate, according to Eq.~\eqref{eq:esd_leakage_short_time}, reads: 
\begin{equation}
\label{eq:gammadeltaleak}
\Gamma^\delta_\mathrm{leak} 
= \frac{\nu^\delta_L + \nu^\delta_R}{\Delta \tau} \approx 
\frac 1 2 \frac{\kappa^2}{{\Delta \tau} }
\left(
\frac{|\delta\mathbf  B_L^\perp|^2}{B_L^2}
+
\frac{|\delta\mathbf  B_R^\perp|^2}{B_R^2}
\right).
\end{equation}
According to Fig.~\ref{fig:leakage_esd}, for our standard parameter set, this leakage rate is $\Gamma^\delta_\mathrm{leak} \approx 10\, \mathrm{Hz}$.

Consider the simple, idealized case when the magnetic-field inhomogeneity is described as a sum of a strong homogeneous contribution assigned to the external magnet, and a weak inhomogeneous contribution having a homogeneous gradient, assigned to the micromagnet.
In that case, increasing the homogeneous, external component of the magnetic field increases the denominators in Eq.~\eqref{eq:gammadeltaleak}, hence decreases the leakage rate $\Gamma^\delta_\mathrm{leak}$.
Consequently, we expect an increased leakage rate due to this mechanism in experiments \cite{Unseld2025} performed in a very low external field, with a strong micromagnet gradient.

\subsection{Role of valley splitting in silicon}
\label{sec:valleysplitting}

Our model includes only the lowest single-particle level in each dot, hence spin-triplet states of the $(0,2)$ charge configurations are omitted.
In a real device, the dots host excited orbitals, the lowest of which lies an energy $E_{\rm orb}$ above the ground-state level.
The $(0,2)$ triplet states $T(0,2)$, in which one electron must occupy this excited level, therefore lie approximately $E_{\rm orb}$ above $S(0,2)$, up to corrections from the Coulomb interaction.

Pauli spin blockade, and hence the spin-to-charge conversion assumed throughout this work, requires the blocked $(1,1)$ triplet-like energy levels to remain below $T(0,2)$.
This restricts the readout point to the detuning window $0<\epsilon-U < E_{\rm orb}$.
Within this window, detuning further from the $(1,1)$--$(0,2)$ anticrossing is advantageous.
The admixture of $S(0,2)$ into the $(1,1)$ states scales as $t_c/(\epsilon-U)$, and the residual-tunneling-assisted transition probabilities in Eq.~\eqref{eq:nu_explicit} scale as $t_c^2/(\epsilon-U)^4$.
Increasing $\epsilon-U$ from $50~\mu\mathrm{eV}$ to $100~\mu\mathrm{eV}$ would therefore suppress both the readout error and the tunneling-induced leakage from these channels by a factor of 16.

As $\epsilon-U$ approaches $E_{\rm orb}$, however, the same mechanism that drives the transitions considered here, namely QPC-modulated tunneling into a doubly occupied state, starts to couple the blocked states to $T(0,2)$ with energy denominators of order $E_{\rm orb}-(\epsilon-U)$.
This lifts the blockade and introduces additional readout errors and leakage.
The optimal readout detuning therefore lies inside the detuning window $0<\epsilon-U < E_{\rm orb}$, rather than at its edge, and $E_{\rm orb}$ ultimately sets how strongly QPC-induced errors can be suppressed by detuning.

In silicon quantum dots, the lowest excited level is often not a lateral orbital excitation but the second conduction-band valley state, so that $E_{\rm orb}$ is replaced by the valley splitting $E_V$, which then sets the readout window~\cite{Tagliaferri2018ValleyReadout}.
Valley splittings in conventional Si/SiGe quantum dots are small, typically $20$--$100~\mu\mathrm{eV}$, and vary strongly from dot to dot~\cite{PaqueletWuetz2022}.
The detuning used here, $\epsilon-U=50~\mu\mathrm{eV}$, is therefore already comparable to $E_V$ in many devices, leaving little room for improvement by detuning alone.
A strategy to reinstate $E_\mathrm{orb}$ as the relevant energy scale, instead of $E_V$, and hence mitigate the adversary effect of a small $E_V$, is to use the (1,3) and (0,4) charge configurations \cite{Philips2022}.

Considerable effort has therefore gone into engineering Si/SiGe heterostructures with larger valley splitting.
Theory predicted that optimized Ge/Si barrier sequences could raise $E_V$ by an order of magnitude~\cite{Zhang2013GeneticValley}, and experiments have since demonstrated enhanced valley splittings in quantum wells with oscillating Ge concentrations~\cite{McJunkin2022WiggleWell} and with engineered Ge profiles~\cite{Stehouwer2025GeProfiles}.
Building on these approaches, a recent study reported a quantum well with meV-scale valley splittings, in which the valley states are pushed above the lowest lateral orbital excitations~\cite{HRL2026DigitalQPU}.
The readout window is then limited by two-electron orbital excitations, as also observed in other Si/SiGe devices~\cite{Jones2019SpinBlockadeSpectroscopy}, and reaches a median of about $200~\mu\mathrm{eV}$~\cite{HRL2026DigitalQPU}.
In such devices the $T(0,2)$ states are moved well away from the readout point, and the detuning could be raised to $\epsilon-U\approx100$--$150~\mu\mathrm{eV}$, which, by the $(\epsilon-U)^{-4}$ scaling above, would suppress the tunneling-assisted readout errors and leakage by more than an order of magnitude.

\section{Conclusions}
\label{sec:conclusions}
We have extended the qubit-measures-qubit framework to study semiconductor spin-qubit readout in a micromagnet-induced inhomogeneous magnetic field.
We first analyzed the simpler charge-qubit case, incorporating instrumental noise and quasistatic QPC charge noise to establish their effects on {measurement rate}, readout infidelity, and optimal integration time.

For spin-qubit readout, we have shown that residual interdot tunneling enables measurement-induced relaxation and leakage, degrading readout fidelity.
We further identified a leakage mechanism, where electrons passing through the QPC shift the orbitals of the DQD hosting the spin qubit, and hence induce unintended spin flips due to the nonzero magnetic field gradient. 
This mechanism causes leakage even at vanishing interdot tunneling ($t_c=0$), where the transitions preserve the $(1,1)$ charge configuration and hence do not affect the readout error; in that sense, this type of leakage remains hidden from the charge sensor.
Analytical rate equations capture the dominant leakage dynamics obtained from the QMQ simulations.

Understanding these charge-preserving spin transitions is particularly relevant for the design and implementation of qubit-reset procedures used between subsequent shots of a quantum algorithm, and for `adaptive' or `dynamical' circuits where qubits are subject to mid-circuit measurements.
The latter application  area includes quantum error correction, a key ingredient for fault-tolerant quantum computers.

We further examined how instrumental noise and quasistatic QPC charge noise affect spin readout in the presence of residual tunneling and electrostatic displacement.
Instrumental noise slows information acquisition, whereas quasistatic QPC charge noise additionally produces a discrimination floor, i.e., a minimum value of readout infidelity.
Within the models considered here, neither instrumental noise nor QPC charge noise changes the unconditional qubit dynamics.
Nevertheless, their effects on charge discrimination modify the optimal readout conditions, and extending the integration time allows existing leakage processes to accumulate.

These results identify complementary roles for readout electronics and device engineering.
Reducing instrumental noise and stabilizing the QPC response improve charge discrimination, while suppressing residual tunneling and limiting displacement-induced transverse magnetic perturbations reduce {infidelity and unwanted measurement back-action}.
Electrostatic screening may also help mitigate electrostatic displacement caused by the charge sensor, although its influence on charge sensitivity requires further investigation.
Together with an appropriate choice of integration time, these insights can guide the development of fast, reliable spin-qubit readout with reduced leakage, supporting mid-circuit measurements and qubit reuse in semiconductor quantum processors.

\section*{Disclosure}

Authors declare no usage of AI tools for conceptualization of this project, or direct calculation. 
AI (Claude Opus 5.5 and ChatGPT Astra 6.3) was used to optimize the performance of the authors' own code; all outputs were checked for consistency.

\section*{Author contributions}

S.D. developed the numerical codes, performed the simulations, prepared the figures, and wrote the first draft of the manuscript. D.S. provided extensive guidance to this project, in applying the theoretical framework he co-developed in Ref.~\cite{svastits_2026_ReadoutSweetSpots}. A.S. analyzed existing micromagnetic simulation results and incorporated the corresponding data into the present study. A.P. conceived and initiated the project, acquired funding, and supervised the work. All authors contributed to the discussion and interpretation of the results and to the revision and editing of the manuscript.

\begin{acknowledgments}
The authors thank \L.~Cywi\'nski and R.~Otten for useful discussions, and
B. Undseth for useful input regarding the micromagnetic field configurations. 
This research was supported by the European Union within the Horizon Europe research and innovation programme via the QLSI2 project, and by the HUN-REN Hungarian Research Network through the Supported Research Groups Programme, HUN-REN-BME-BCE Quantum Technology Research Group (TKCS-2024/34), and by the Ministry of Culture and Innovation of Hungary through the EKÖP\_KDP-24-1-BME-2 funding scheme.
\end{acknowledgments}

\section*{Data Availability}
The code and data supporting this article’s findings are freely accessible at \cite{das_2026_25532644}.

\appendix

\section{Local magnetic fields induced by a micromagnet and tunneling-assisted transition probabilities}
\label{app:micromagnet-rates}

The tunneling-assisted transitions discussed in Sec.~\ref{subsec:rotated_basis} are determined by the local static magnetic fields and the residual interdot tunnel coupling. 
The micromagnet field-profile data used for this work is inspired by the experiment in Ref.~\cite{unseld2025Zenodo}.
The local fields at the left and right quantum dots, expressed in the laboratory frame $\mathbf{x}^{\rm{lab}}$, are
\begin{subequations}
    \begin{align}
        \mathbf B_L^{\mathrm{lab}} &= (7.371,\, 225.459,\, 8.061)\ \mathrm{mT},\\
        \mathbf B_R^{\mathrm{lab}} &= (9.012,\, 228.035,\, 26.536)\ \mathrm{mT}.
    \end{align}
    \label{eq:mag_field_lab_frame}
\end{subequations}
We use a frame such that the magnetic field in the right dot points in the $z$ direction and the magnetic field in the left dot points in the $x-z$ plane, as shown by Eq.~\eqref{eq:mu_mag_field}. 
We denote the rotation from the lab frame to our reference frame by $\mathcal{R}$, i.e., $\mathbf{B}_{L/R} = \mathcal{R}\mathbf{B}_{L/R}^{\rm lab}$. 
In this frame,
\begin{subequations}
    \begin{align}
        {\mathbf B}_L &= (18.112,\,  0,\, 224.996)\ \mathrm{mT},\\
        {\mathbf B}_R &= (0,\, 0,\, 229.75)\ \mathrm{mT}.
    \end{align}
    \label{eq:mag_field_Rdot_frame}
\end{subequations}
The corresponding angular misalignment defined in Eq.~\eqref{eq:magfield_angle} is
\begin{equation}
\theta_{LR}
=
4.6^\circ.
\end{equation}

Figure~\ref{fig:g1j-angle} shows the transition probabilities $\nu_{ij}$ as a function of the left--right field misalignment for a residual tunneling, $t_c=2~\mu\mathrm{eV}$. 
This variation is generated by changing the transverse component of the left-dot field while keeping the right-dot field aligned with the quantization axis. 

The electrostatic-displacement-induced transition probabilities $\nu_{23}^\delta, \nu_{24}^\delta, \nu_{35}^\delta$ and $\nu_{45}^\delta$ in Eq.~\eqref{eq:esd_channels} are not included in Fig.~\ref{fig:g1j-angle}. 
Unlike the tunneling-assisted transition probabilities, these depend additionally on the local micromagnetic-field gradients and on the electrostatic displacements of the two orbitals. Since the gradients at the two dots are distinct and do not vary uniquely with $\theta_{LR}$, an angular scan alone does not provide a well-defined parametrization of the electrostatic-displacement-induced rates. These transition probabilities are therefore evaluated only for the physical device configuration described in Appendix~\ref{app:esd-electrostatics}.

\begin{figure}[t]
    \centering
    \includegraphics[width=1\linewidth]{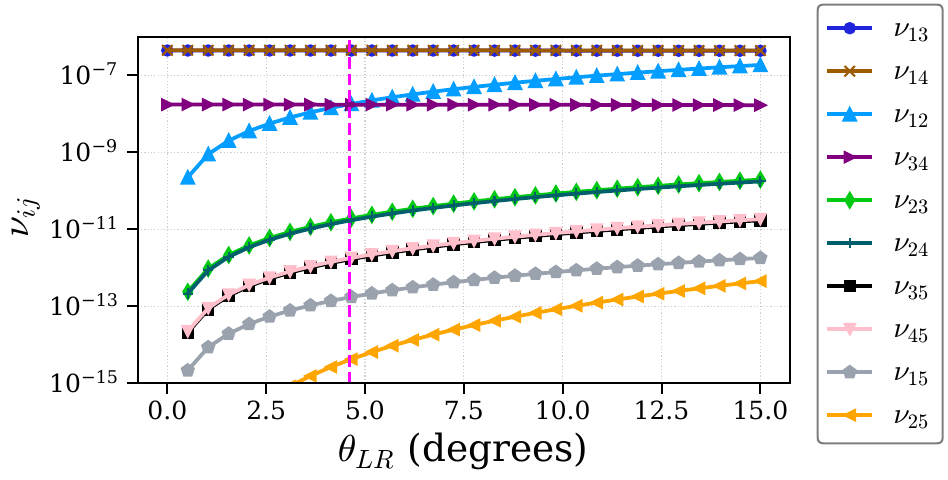}
    \caption{
    Tunneling-assisted transition probabilities $\nu_{ij}$ per QMQ indirect measurement time interval, versus the angular misalignment $\theta_{LR}$ between the local magnetic fields, for $t_c =2~\mu\mathrm{eV}$. The vertical dashed line marks the physical device configuration, $\theta_{LR}\simeq4.6^\circ$.
    For the magnetic field values, see Eq.~\eqref{eq:mag_field_Rdot_frame} and text below that.
    }
    \label{fig:g1j-angle}
\end{figure}

\section{Electrostatic displacement induced by a QPC charge}
\label{app:esd-electrostatics}
In this Appendix, we describe the electrostatic model used to estimate the displacement of the DQD orbitals caused by a charge passing through the nearby QPC. We focus on the blocked $(1,1)$-like readout branch, for which one electron occupies each quantum dot. 
The resulting orbital displacements are subsequently converted into effective magnetic-field changes through the spatially varying micromagnet field, as discussed in Sec.~\ref{subsec:ESD_leakage}.

\subsection{Electrostatic potential and coupled displacements}
\label{app:electrostatics}
%
We assume that the left dot, the right dot and the QPC constriction lie on a common line, which we take as the $x$ axis in this subsection. 
This axis is the $x^{\rm lab}$ axis of App.~\ref{app:micromagnet-rates} where the magnetic fields are defined in Eq.~\eqref{eq:mag_field_lab_frame}; it does not coincide with the $x$ axis of the magnetic-field frame of App.~\ref{app:micromagnet-rates} expressed in Eq.~\eqref{eq:mag_field_Rdot_frame}. 
The confinement minima of the left dot, the right dot and the QPC are at $x=0$, $d_1$ and $d_1+d_2$, respectively, and the QPC current flows along $y$. 
For simplicity, we describe the confinement of all three charges along $x$ by the same harmonic potential $\frac{1}{2}m^*\omega_0^2 x_a^2$, where $x_a$ ($a=L,R,Q$) is the displacement of the charge, in $a$-confinement, from its confinement minimum. 
The potential near the QPC-constriction can be written as,
\begin{equation}
    V_{\mathrm{QPC}}(x_Q, y_Q)
    =V_{\mathrm b}
    +\frac{1}{2}m^{\ast}\omega_0^2(x_Q)^2
    -\frac{1}{2}m^{\ast}\omega_{\parallel}^2y_Q^2,
    \label{eq:qpc-saddle-potential}
\end{equation}
where $\omega_{0}$ is the transverse frequency and the inverted parabola along $y_Q$ describes the transport direction with longitudinal frequency $\omega_{\parallel}$.
We represent the passing QPC charge by a point charge at the centre of the constriction and determine the displacements quasistatically. The lateral charge separations are 
\begin{subequations}\label{eq:B_sep}
    \begin{align}
        r_{LR} &= d_1 + x_R - x_L, \\
        r_{LQ} &= d_1 + d_2 + x_Q - x_L, \\
        r_{RQ} &= d_2 + x_Q - x_R.
    \end{align}
\end{subequations}

We model the metallic gates as an infinite grounded conducting plane located a distance $h$ above the two-dimensional electron gas (2DEG). 
The screened interaction between two point charges $e_1$ and $e_2$ 
separated laterally by $r$ is
\begin{equation}
    V_h(r, e_1, e_2)
    =\frac{e_1 e_2}{4\pi\epsilon_0\epsilon_r}
    \left[\frac{1}{r}-\frac{1}{\sqrt{r^2+4h^2}}\right],
    \label{eq:screened-coulomb-potential}
\end{equation}
where $\epsilon_r$ is the relative permittivity.
The second term accounts for the image charges in the metallic gate.
Self-image energies are independent of the displacements parallel to the plane and do not affect the equilibrium positions.

When the QPC charge is present, the total electrostatic energy is
\begin{align}
    \mathcal V_{\mathrm{on}}(x_L,x_R,x_Q)
    ={}&\frac{1}{2}m^{\ast}\omega_0^2
    \left(x_L^2+x_R^2+x_Q^2\right)    \nonumber\\
    & +V_h(r_{LQ}, e, e_Q)+V_h(r_{RQ}, e, e_Q) \nonumber\\
    & +V_h(r_{LR}, e, e), 
    \label{eq:total-potential-qpc-on}
\end{align}
where $m^{\ast}$ is the electron effective mass, $e$ is the charge of the DQD electrons and $e_Q$ is the effective charge of the QPC electron felt by the DQD.
The effective charge of the QPC electrons can be less than $e$ if the QPC electrons are not well localized and, consequently, at any given time only a fraction of the electron charge interacts with the DQD charges. 
We show in App.~\ref{app:H-int-delta-explanation} that the value of $e_Q$ drops out of the QMQ interaction Hamiltonian $\hat{H}_{\rm int}$.
In the absence of the QPC charge, the potential energy reduces to
\begin{equation}
    \mathcal V_{\mathrm{off}}(x_L,x_R)
    =\frac{1}{2}m^{\ast}\omega_0^2
    \left(x_L^2+x_R^2\right)+V_h(r_{LR}, e, e).
    \label{eq:total-potential-qpc-off}
\end{equation}
The potential energies can be expressed similarly for the $(0, 2)$ charge state, 
\begin{align}
    \mathcal{V}_{\rm on}^{(0, 2)}(x_R, x_Q) &= \frac{1}{2}m^*\omega_0^2 \obr{2x_R^2 + x_Q^2} + V_h(r_{RQ}, 2e, e_Q), \\
    \mathcal{V}_{\rm off}^{(0, 2)}(x_R) &= \frac{1}{2}m^*\omega_0^2 \cdot 2x_R^2.
\end{align}
These definitions omit the Coulomb interaction energy of the two electrons in dot $R$.

The equilibrium displacements of the $(1, 1)$ charge states follow from solving the equations
\begin{subequations}
\label{eq:electrostatic-equilibrium}
    \begin{align}
        \frac{\partial \mathcal V_{\mathrm{on}}^{}}{\partial x_a}
        &=0,\qquad a=L,R,Q,\\
        \frac{\partial \mathcal V_{\mathrm{off}}^{}}{\partial x_a}
        &=0,\qquad a=L,R.
    \end{align}
\end{subequations}
The equilibrium positions of the $(0, 2)$ charge states are determined analogously.

Thus, the QPC displacement $x_Q$ is determined together with the two dot displacements.
The displacement induced specifically by the QPC charge is
\begin{equation}
    \delta x_a=x_a^{(\mathrm{on})}-x_a^{(\mathrm{off})},
    \qquad a=L,R.
    \label{eq:esd-definition}
\end{equation}
Subtracting the two configurations removes the static dot displacement caused by the mutual DQD repulsion.

Expanding Eq.~\eqref{eq:electrostatic-equilibrium} to first order in $x_a$ and using $m^{\ast}=0.19m_e$ ($m_e$ = rest mass of a free electron), $e = 1.602 \times10^{-19}$ C and $\epsilon_r=11.7$ for silicon, and $d_1=100~\mathrm{nm}$, $d_2=180~\mathrm{nm}$,  $\omega_0=6.43\times10^{11}~\mathrm{s}^{-1}$, and $h=30~\mathrm{nm}$ gives
\begin{align}
    \delta x_L&= -0.432 \frac{e_Q}{e}~\mathrm{nm},\qquad
    \delta x_R=-1.102\frac{e_Q}{e}~\mathrm{nm}, \nonumber \\
    x_Q^{(\mathrm{on})}&= 1.535 \frac{e_Q}{e}~\mathrm{nm}.
    \label{eq:numerical-esd-values}
\end{align}
The negative displacements indicate motion away from the QPC with respect to the equilibrium positions of the electrons in the DQD.
The screened interaction vanishes as $h\to0$ and approaches the unscreened Coulomb interaction as $h\to\infty$.
Bringing the metallic plane closer to the electron layer therefore suppresses the QPC-induced dot displacements, as shown in Fig.~\ref{fig:esd_shifts}. 
{Note that all displacements are along the line connecting the DQD and the QPC. This direction does not coincide with the $x$ axis of the coordinate system introduced for the magnetic fields in App.~\ref{app:micromagnet-rates}.}

\begin{figure}[t]
    \centering
    \includegraphics[width=\linewidth]{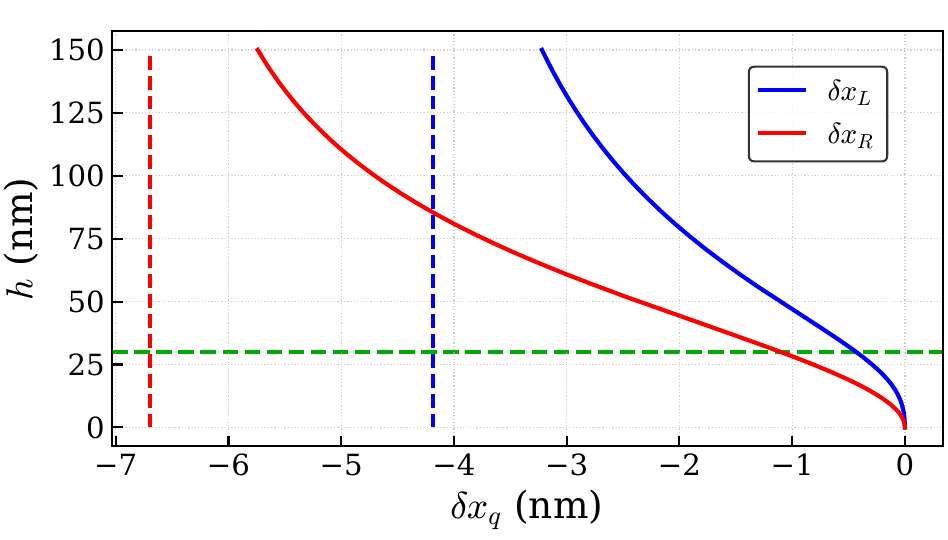}
    \caption{
    {QPC-induced electrostatic displacements. 
    The electrostatic displacements of the left-dot (blue) and right-dot (red) orbitals are plotted as a function of the distance $h$ between the metallic plane and the 2DEG, obtained from Eq.~\eqref{eq:electrostatic-equilibrium} with $e_Q = e$.}
    Negative displacement denotes motion away from the QPC.
    The green horizontal dashed line marks $h=30~\mathrm{nm}$; the blue and red vertical dashed lines mark the respective unscreened limits $h\to\infty$.
    Smaller $h$ produces stronger screening and hence smaller displacements.
    }
    \label{fig:esd_shifts}
\end{figure}

\subsection{Conversion into magnetic-field fluctuations}
\label{app:esd-magnetic-conversion}
%
The electrostatic calculation described above determines the orbital displacements $\delta \mathbf{r}_L$ and $\delta \mathbf{r}_R$ produced by the presence of a QPC charge near the constriction. In a homogeneous magnetic field, these displacements would not modify the spin Hamiltonian. 
{The micromagnet, however, introduces a spatially varying magnetic field. 
Therefore, the orbital displacements change the magnetic fields felt by the electrons.}

The DQD orbitals are displaced along the $x^{\rm lab}$ direction in the lab frame. The corresponding field gradients (inspired by Ref.~\cite{unseld2025Zenodo}) at the equilibrium positions of the two dots are
\begin{align}
    \left.
    \frac{\partial\mathbf B_L^{\mathrm{lab}}}{\partial x^{\rm lab}}
    \right|_{\mathbf r_L}
    &=
    (0.050,\,0.072,\,0.320)
    \ {\rm mT\,nm^{-1}},
    \label{eq:grad-BL-lab}
    \\
    \left.
    \frac{\partial\mathbf B_R^{\mathrm{lab}}}{\partial x^{\rm lab}}
    \right|_{\mathbf r_R}
    &= 
    (0.007,\,0.019,\,0.372)
    \ {\rm mT\,nm^{-1}}.
    \label{eq:grad-BR-lab}
\end{align}
These gradient vectors are expressed in the laboratory frame. They are different at the two dot positions because the micromagnet stray field is spatially nonuniform.

For a displacement
\begin{equation}
    \delta\mathbf r_q
    =
    \delta x_q^{\rm lab}\,\hat{\mathbf x}^{\rm lab},
    \qquad
    q=L,R,             
\end{equation}
the induced magnetic-field perturbation is, to first order,
\begin{equation}
    \delta\mathbf B_q^{\rm lab}
    =
    \left.
    \left(
    \delta\mathbf r_q\cdot\nabla
    \right)
    \mathbf B^{\mathrm{lab}}(\mathbf r)
    \right|_{\mathbf r=\mathbf r_q}
    =
    \delta x_q^{\rm lab}
    \left.
    \frac{\partial\mathbf B^{\mathrm{lab}}_q}{\partial x^{\rm lab}}
    \right|_{\mathbf r_q}.
    \label{eq:esd-field-lab}
\end{equation}
Using the displacement values in Eq.~\eqref{eq:numerical-esd-values}, Eq.~\eqref{eq:esd-field-lab} gives
\begin{subequations}
    \begin{align}
        \delta\mathbf B_L^{\rm lab} &= \frac{e_Q}{e} (-0.022,\,-0.031,\,-0.138)\ \mathrm{mT},\\
        \delta\mathbf B_R^{\rm lab} &= \frac{e_Q}{e} (-0.008,\,-0.021,\,-0.410)\ \mathrm{mT}.
    \end{align}
    \label{eq:dBR_esd_lab_frame}
\end{subequations}
To use these perturbations consistently in the spin Hamiltonian, the same rotation $\mathcal R$ introduced in Appendix~\ref{app:micromagnet-rates} is applied to both vectors,
\begin{equation}
\delta{\mathbf B}_q^{}
=
\mathcal R\,
\delta\mathbf B_q^{\rm lab}.
\label{eq:rotate-esd-field}
\end{equation}
Recall that $\mathcal R$ aligns the static right-dot field with the new $z$ axis and places the static left-dot field in the $x$--$z$ plane as stated in Sec.~\ref{sec:spin-qubit}. 
The resulting electrostatic-displacement-induced field perturbations are
\begin{subequations}
        \begin{align}
        \delta{\mathbf B}_L^{} &= \frac{e_Q}{e} (0.135,\,0.009,\,-0.048)\ \mathrm{mT}, \\
        \delta{\mathbf B}_R^{} &= \frac{e_Q}{e} (0.404,\,-0.028,\,-0.068)\ \mathrm{mT}.
    \end{align}
    \label{eq:dBR_esd_rdot_frame}
\end{subequations}
These values are used for the numerical simulations including electrostatic-displacement.

\subsection{Interaction Hamiltonian $\hat{H}_{\rm int}^\delta$ due to electrostatic displacement}
\label{app:H-int-delta-explanation}
Here, we explain how the magnetic field fluctuations induced by the QPC charges lead to the effective interaction Hamiltonian $\hat{H}_{\rm int}^\delta$ and estimate its magnitude.

First, we give a short intuitive explanation for the appearance of $\hat{H}_{\rm int}^\delta$.
The QPC electrons displace the electrons in the DQD as explained in App.~\ref{app:esd-electrostatics}. 
Due to this displacement and the magnetic field gradient, the magnetic field felt by the DQD electrons is different if there is an electron in the QPC.
Consequently, the Zeeman energies of the DQD electrons change. 
For example, for the state $\ket{\uparrow\uparrow}$, the Zeeman energy increases by $\muB g \obr{{\delta \mathbf B}_{L}\cdot\mathbf{B}_L/B_L + \delta \mathbf B_{R}\cdot \mathbf B_R/B_R }/2$. 
Similarly, for $\ket{\downarrow\downarrow}$, the Zeeman energy change is $-\muB g \obr{{\delta \mathbf B}_{L}\cdot\mathbf{B}_L/B_L + \delta \mathbf B_{R}\cdot \mathbf B_R/B_R }/2$.
The QPC electrons pay for this Zeeman energy change, meaning that they feel a higher effective potential barrier height if the DQD state is $\ket{\uparrow\uparrow}$ than if it is $\ket{\downarrow\downarrow}$.
Consequently, the transmission probability of the QPC electrons has a slight dependence on the spin state of the DQD.

Note that this argument relies on the assumption that the DQD electrons adiabatically follow the instantaneous orbital ground state of their respective quantum dots, which is modulated by the passing QPC electrons. 
This assumption is justified, since the modulation happens on a timescale of $\Delta \tau \sim 0.1~\mathrm{ns}$ and the typical level spacing of quantum dots is much larger than $2\pi\hbar/\Delta\tau$.

Next, we formalize the intuitive explanation above. 
For simplicity, we assume that the effective potential barrier can be characterized by a single parameter, the potential energy difference caused by adding a charge $e_Q$ to the middle of the QPC. This can be expressed as
\begin{align}
    U(\ket{\psi}) = V(\ket{\psi}, 1) - V(\ket{\psi}, 0),
\end{align}
where $V(\ket{\psi}, 1)$ and $V(\ket{\psi}, 0)$ are the combined potential energy expectation values of the DQD and the QPC with and without an electron in the QPC, with the DQD state $\ket{\psi}\in \mathrm{span}\{\ket{\downarrow\downarrow}, \ket{\downarrow\uparrow}, \ket{\uparrow\downarrow}, \ket{\uparrow\uparrow}, \ket{S(0, 2)}\}$.
For the upcoming discussion, we assume that the change of the DQD state is negligible while a single electron passes the QPC, which is consistent with the QMQ model.
Therefore, the electron feels the potential energy $U(\ket{\psi})$ if the DQD state is $\ket{\psi}$ before the electron reaches the QPC.

For example, for the state $\ket{\downarrow\downarrow}$,
\begin{align}
    U(\ket{\downarrow\downarrow}) &= \mathcal{V}_{\rm on}\left(x_L^{\rm (on)}, x_R^{\rm (on)}, x_Q^{\rm (on)}\right) - \mathcal{V}_{\rm off}\left(x_L^{\rm (off)}, x_R^{\rm (off)}\right) \notag\\
    &- \frac{1}{2}\muB g \left(\delta \mathbf B_{L} \cdot \frac{\mathbf{B}_L}{B_L} + \delta \mathbf B_{R} \cdot \frac{\mathbf{B}_R}{B_R} \right) \notag\\
    &\equiv U_0 - \frac{1}{2}\muB g \left(\delta \mathbf B_{L} \cdot \frac{\mathbf{B}_L}{B_L} + \delta \mathbf B_{R} \cdot \frac{\mathbf{B}_R}{B_R} \right).
\end{align}
In the final expression, we implicitly defined $U_0$.
Similarly for the state $\ket{S(0, 2)}$, 
\begin{align}
    U(\ket{S(0,2)}) &= \mathcal{V}_{\rm on}^{(0, 2)}\left(x_R^{(0, 2, 1)}, x_Q^{(0, 2, 1)}\right) - \mathcal{V}_{\rm off}^{(0, 2)}\left(x_R^{(0, 2, 0)}\right) \notag \\
    &\equiv U_0 + U_{\delta\gamma}.
\end{align}
Here, we introduced the notation $x_R^{(0, 2, 1)}$, $x_Q^{(0, 2, 1)}$ and $x_R^{(0, 2, 0)}$ for the equilibrium positions corresponding to the charge states indicated in the superscripts.
The final expression implicitly defines $U_{\delta\gamma}$, which is the origin of our $\delta\gamma$ term.
It can be determined from the electrostatic calculation in App.~\ref{app:electrostatics}.
For an arbitrary DQD state, we similarly obtain
\begin{align}
    U(\ket{\psi}) &= U_0 + \bra{\psi} \hat{U}\ket{\psi}, \quad \text{with} \notag\\
    \hat{U} &= U_{\delta\gamma}\ketbra{S(0,2)}{S(0,2)}  \notag\\
    & +\frac{1}{2}\muB g \left(\delta\mathbf{B}_L \cdot \hat{\bm\sigma}_L + \delta\mathbf{B}_R \cdot \hat{\bm\sigma}_R \right).
\end{align}

In the QMQ model, the barrier height is taken into account indirectly. 
We denote by $\gamma(U)$ the value of $\gamma$ that yields the same transmission probability as the barrier height $U$ for a QPC not coupled to the DQD.
The parameters appearing in the model Hamiltonian are expressed as $\gamma(U_0) \equiv \gamma$ and $\gamma(U_0 +U_{\delta\gamma}) = \gamma -\delta\gamma$.
Expanding $\gamma(U)$ to first order around $U_0$, we get
\begin{align}
    \gamma(U_0 + U_{\delta \gamma}) \approx \gamma(U_0) + U_{\delta\gamma} \frac{\partial \gamma}{\partial U} = \gamma - \delta\gamma.
\end{align}
Defining $\kappa \equiv \partial \gamma /\partial U$, we find $\kappa = - \delta\gamma/U_{\delta\gamma} \approx -e/(42.7 e_Q)$.
Using the same expansion for $\gamma(U(\ket{\psi}))$, we obtain
\begin{align}
    \gamma(U(\ket{\psi})) \approx \gamma + \kappa \bra{\psi} \hat{U} \ket{\psi}.
\end{align}
This yields the interaction Hamiltonian in Eq.~\eqref{eq:Hint_full_spin}
\begin{align}
    \hat H _{\rm int} &= -\delta\gamma \ketbra{S(0,2)}{S(0,2)} \otimes \hat\tau_x \notag\\
    &+ \kappa \frac{1}{2}\muB g \left(\delta\mathbf{B}_L \cdot \hat{\bm \sigma}_L + \delta\mathbf{B}_R \cdot \hat{\bm \sigma}_R \right) \otimes \hat\tau_x.
    \label{eq:Hint-kappa}
\end{align}
Notice that the effective QPC charge drops out, since $\kappa \sim 1/e_Q$ and $\delta B_{L/R} \sim \delta x_{L/R}\sim  e_Q$.

\bibliography{readout_micromagnet}

\end{document}